\documentclass[authoryear,a4paper,review,nopreprintline]{elsarticle}
\usepackage{amsmath,amsfonts}
\usepackage{booktabs,graphicx,tikz}
\newtheorem{proposition}{Proposition}
\newtheorem{corollary}{Corollary}
\newdefinition{definition}{Definition}
\newdefinition{remark}{Remark}
\usepackage[left=1in,right=1in,top=1.4in,bottom=1.4in]{geometry}
\usepackage[bottom]{footmisc}
\usepackage{float}
\floatstyle{plaintop}
\newfloat{algorithm}{htbp}{loa}
\floatname{algorithm}{Algorithm}
\usepackage[colorlinks=true,linkcolor=red,citecolor=blue,urlcolor=blue,bookmarksnumbered=true]{hyperref}

\makeatletter
\patchcmd{\emailauthor}{\ttfamily\expandafter\strip@prefix\meaning\@@tmp}
  {\href{mailto:\@@tmp}{\texttt{\@@tmp}}}{}
  {\PackageError{manuscript}{Could not link the elsarticle email addresses}{}}
\makeatother
\hypersetup{pdftitle={Exact Simulation of the SABR Model: The General Case},
            pdfauthor={Haodong Gao and Siyi Wang}}

\begin{document}
\begin{frontmatter}
\title{Exact Simulation of the SABR Model: The General Case}
\author{Haodong Gao}
\ead{hgao893@connect.hkust-gz.edu.cn} 
\author{Siyi Wang\corref{corresponding}}
\ead{swangbz@connect.ust.hk}
\cortext[corresponding]{Corresponding author.}
\address{Thrust of Financial Technology, The Hong Kong University of Science and Technology (Guangzhou)}
\begin{abstract}
The stochastic alpha-beta-rho (SABR) model is widely used in interest rate and foreign exchange markets, where practitioners rely on Monte Carlo simulation for risk management and model calibration.
The exact simulation of the SABR model has remained an open problem for over two decades since its introduction by \cite{hagan2002}. 
\cite{cai2017} proposed an exact simulation method when the elasticity $\beta=1$ or the correlation $\rho=0$; otherwise, their method serves as an interesting approximation.
In this paper, we provide a complete solution to this problem by developing an exact simulation method under general parameter settings, with either the absorbing or the reflecting boundary condition at zero.
We construct a Fourier–Laplace transform of the conditional distribution function required for sampling and derive an exact formula for the resulting transform by solving a second-order linear ordinary differential equation (ODE).
We quantify various sources of error that are conventionally treated as negligible in the exact simulation literature, and theoretically show that their combined effect can be easily made arbitrarily small.
The numerical experiments demonstrate that our method outperforms other competing simulation methods when the exact simulation of the SABR model has previously been unavailable.
\end{abstract}
\end{frontmatter}
 
\section{Introduction}\label{sec:introduction}

When working with stochastic volatility models, Monte Carlo simulation is widely used for risk management and model calibration. 
Unlike other stochastic volatility models, however, exact simulation under the SABR model has remained an open problem for more than 20 years since its introduction by \cite{hagan2002}. \cite{cai2017} provided a nice ``partial solution'' to this problem. Specifically, they developed an exact simulation method for the SABR model when either $\beta=1$ or $\rho=0$. In other cases, their method serves as an interesting approximation. A substantial body of research on the simulation of the SABR model has been built upon and sought to improve this best available “partial solution”; see, e.g., \cite{chen2012}, \cite{cui2021}, and \cite{kyriakou2024}. 

Unfortunately, none of these methods turns out to be exact under general parameter settings of the SABR model. The fundamental reason is that these methods rely on the conditional distribution of the forward price (of the underlying asset) derived by \cite{islah2009}. This distribution only provides an approximation when $\rho\neq 0$. Although some studies have attempted to improve this conditional distribution by correcting the martingale condition, the resulting distribution remains approximate; see, e.g., \cite{leitao2017} and \cite{choi2026}.

In parallel, some studies have attempted to develop unified simulation methods for general stochastic volatility models; see, e.g., \cite{zeng2023} and \cite{brignoneJunike2026}. However, these methods are likewise unable to handle the simulation of the SABR model due to its constant-elasticity-of-variance (CEV) feature.

In this paper, we provide a “complete solution” to the exact simulation problem of the SABR model. Here, the term ``exact simulation'' is understood in exactly the same sense as in \cite{broadieKaya2006} and \cite{cai2017}. That is, we only neglect the bisection search error in inverse transform sampling and the discretization and truncation errors related to numerical transform inversion, all of which can be controlled to be arbitrarily small, e.g., $10^{-10}$. Our novel exact simulation method relies on a special transform, which we refer to as the \textit{Fourier-Laplace transform}. By solving this transform exactly and applying numerical transform inversion, we obtain the exact distribution under the general parameter setting of the SABR model. It is also worth noting that our method covers both types of boundary conditions considered in the literature. 
Furthermore, all exact simulation methods are also inherently biased. We go beyond exact simulation by quantifying the different sources of error that arise in our exact simulation method and establishing a detailed error analysis. In particular, we investigate the combined effects of several sources of error and rigorously show that their cumulative effect remains negligible, i.e., can be easily controlled to be arbitrarily small.

We conduct a series of numerical experiments to demonstrate the effectiveness of our exact simulation method. The results show that (i) our method outperforms all competing methods when the exact simulation of the SABR model has previously been unavailable, i.e., when $\beta\neq 1$ and $\rho\neq 0$; (ii) despite adopting a completely different simulation framework from that of \cite{cai2017}, our method achieves almost the same standard errors for option price estimates, without sacrificing statistical efficiency.

The rest of this paper is organized as follows. Section~\ref{sec:sabr-model} introduces the SABR model and a change of variable technique.a Section~\ref{sec:exact-simulation} develops an exact simulation algorithm for the SABR model which relies on the Fourier–Laplace transform. Section~\ref{sec:error-analysis} provides the error analysis of our exact simulation algorithm. Section~\ref{sec:efficient-sampling} further presents a technique for efficient inverse transform sampling. In Section~\ref{sec:numerical-experiments}, we conduct numerical experiments to demonstrate the performance of the proposed exact simulation method. Section~\ref{sec:conclusion} concludes the paper. All technical proofs are deferred to appendices.

\section{The SABR Model}\label{sec:sabr-model}

Fix a maturity $T>0$, and let $F_t$ denote the forward price and $\alpha_t$ its volatility factor at time $t\in[0,T]$.
Let $W^{(1)}$ and $W^{(2)}$ be independent standard Brownian motions on a probability space $(\Omega,\mathcal F,\mathbb P)$, and let $(\mathcal F_t)_{t\ge0}$ be their joint natural filtration.
Under the SABR model with $F_0>0$ and $\alpha_0>0$, $F_t$ and $\alpha_t$ satisfy
\begin{align}
  dF_t
  &= \alpha_t F_t^\beta
  \left(\sqrt{1-\rho^2}\,dW_t^{(1)}+\rho\,dW_t^{(2)}\right),
  \label{eq:sabr-forward}\\
  d\alpha_t
  &= \nu\alpha_t\,dW_t^{(2)},
  \label{eq:sabr-volatility}
\end{align}
where $\beta\in[0,1]$, $\rho\in[-1,1]$, and $\nu>0$ are constant.
The SABR model extends the constant elasticity of variance (CEV) diffusion to the case where the volatility factor $\alpha_t$ follows a geometric Brownian motion.

When $\beta=1$, $F_t$ almost surely remains strictly positive at all finite times, so no boundary condition at zero is needed.
When $0\le\beta<1$, we take $F_t$ to be nonnegative.
The forward price satisfies~\eqref{eq:sabr-forward} up to its first visit to zero, and a boundary condition specifies how it continues if it reaches zero.
Following \citet[Section~2.1]{cai2017}, we consider two boundary conditions at zero.
Under the absorbing boundary condition, which is admissible for $0\le\beta<1$, $F_t$ stays at zero after its first visit.
The reflecting boundary condition is admissible only for $0\le\beta<1/2$ \citep[Section~2]{islah2011}.
Under this condition, $F_t$ leaves zero immediately after each visit and spends zero time there (see \ref{app:boundary-conditions}).

Given the initial values $(F_0,\alpha_0)$ and a maturity $T>0$, we develop a method for exact simulation of $(F_T,\alpha_T)$ from its joint distribution for every correlation $\rho\in(-1,1)$ under either the absorbing boundary condition ($0\le\beta<1$) or the reflecting boundary condition ($0\le\beta<1/2$).

\subsection{A change of variables from \texorpdfstring{$(F,\alpha)$ to $(R,V)$}{(F, alpha) to (R, V)}}

We rescale time $t$ and maturity $T$ by setting
\begin{equation}\label{eq:sabr-time-scale}
  s=\nu^2t, \qquad \tau=\nu^2T.
\end{equation}
For $0\le\beta<1$, define the ratio $R_s$ and the log change in volatility $V_s$ by
\begin{equation}\label{eq:sabr-variables}
  R_s=\frac{\nu F_t^{1-\beta}}{(1-\beta)\alpha_t},
  \qquad V_s=\log\!\left(\frac{\alpha_t}{\alpha_0}\right).
\end{equation}
By Brownian scaling, the processes $B_s^{(i)}=\nu W_{s/\nu^2}^{(i)}$, $i=1,2$, are independent standard Brownian motions.
Applying It\^o's formula to the variables in~\eqref{eq:sabr-variables} and using~\eqref{eq:sabr-forward}--\eqref{eq:sabr-time-scale} gives
\begin{align}
  dR_s &= \left(R_s-\rho-\frac{\beta}{2(1-\beta)R_s}\right)ds
  +\sqrt{1-\rho^2}\,dB_s^{(1)}+(\rho-R_s)\,dB_s^{(2)},
  \qquad R_s>0, \label{eq:sabr-ratio-sde}\\
  dV_s &= -\tfrac12\,ds+dB_s^{(2)}. \label{eq:sabr-log-vol-sde}
\end{align}

The time scaling in~\eqref{eq:sabr-time-scale} and the change of variables in~\eqref{eq:sabr-variables} are both invertible, so the joint distribution of $(R_\tau,V_\tau)$ determines that of $(F_T,\alpha_T)$.
By~\eqref{eq:sabr-log-vol-sde}, we can sample $V_\tau$ directly from $N(-\tau/2,\tau)$.
It remains to sample $R_\tau$ conditional on $V_\tau$.
The coefficients in~\eqref{eq:sabr-ratio-sde} depend on the state only through $R_s$, which allows us to work with a partial differential equation in a single spatial variable when computing this conditional distribution (see~\eqref{eq:chi-pde} in Section~\ref{sec:fl-tail}).

\section{Exact Simulation of the SABR Model}\label{sec:exact-simulation}

We develop an exact simulation algorithm for the SABR model using the following three-step framework.
Given the initial values $(F_0,\alpha_0)$ and a maturity $T>0$, the algorithm generates a sample from the joint distribution of $(F_T,\alpha_T)$.
We simulate $(R_\tau,V_\tau)$ starting from $R_0=\nu F_0^{1-\beta}/[(1-\beta)\alpha_0]$ and $V_0=\log(\alpha_0/\alpha_0)=0$, as given by~\eqref{eq:sabr-variables}.
We then recover $(F_T,\alpha_T)$ by inverting~\eqref{eq:sabr-time-scale} and~\eqref{eq:sabr-variables} at $s=\tau$.

\begin{center}
\setlength{\fboxsep}{10pt}
\setlength{\fboxrule}{0.5pt}
\fcolorbox{black!55}{white}{%
\begin{minipage}{\dimexpr0.98\linewidth-2\fboxsep-2\fboxrule\relax}
{\centering\textbf{An Exact Simulation Framework for the SABR Model}\par}
\begin{list}{}{%
  \settowidth{\labelwidth}{\textbf{Step 1.}}%
  \setlength{\labelsep}{0.75em}%
  \setlength{\leftmargin}{\dimexpr\labelwidth+\labelsep\relax}%
  \setlength{\topsep}{6pt}%
  \setlength{\partopsep}{0pt}%
  \setlength{\itemsep}{3pt}%
  \setlength{\parsep}{0pt}%
  \renewcommand*{\makelabel}[1]{\textbf{#1}\hfil}%
}
  \item[Step 1.] Generate a sample from the distribution of $V_\tau$ given $V_0=0$.
  \item[Step 2.] Sample from $R_\tau$ given $V_\tau$ and $R_0$ using inverse transform sampling.
  \item[Step 3.] Recover $(F_T,\alpha_T)$ from $(R_\tau,V_\tau)$ using~\eqref{eq:sabr-time-scale} and~\eqref{eq:sabr-variables}.
\end{list}
\end{minipage}}
\end{center}

\subsection{Sampling from \texorpdfstring{$V_\tau$}{V-tau} Given \texorpdfstring{$V_0$}{V0}}\label{sec:sample-vol}

It follows from~\eqref{eq:sabr-log-vol-sde} and $V_0=0$ that $V_\tau\sim N(-\tau/2,\tau)$.
We can therefore sample $V_\tau$ directly from this distribution.

\subsection{Sampling from \texorpdfstring{$R_\tau$}{R-tau} Given \texorpdfstring{$V_\tau$ and $R_0$}{V-tau and R0}}

Given the value $V_\tau=v$ generated in Step~1, we use inverse transform sampling to obtain $R_\tau$.
With the initial value $R_0$ fixed, the conditional cumulative distribution function (CDF) of $R_\tau$ is
\begin{equation}\label{eq:ratio-cdf}
  H_v(b)=\mathbb P(R_\tau\le b\mid V_\tau=v),\qquad b\ge0,\quad v\in\mathbb R.
\end{equation}

Generate $U$ uniformly on $(0,1)$ and use the generalized inverse of $H_v$ to obtain
\begin{equation}\label{eq:ratio-quantile}
  R_\tau=H_v^{-1}(U),\qquad\text{where}\quad
  H_v^{-1}(u)=\inf\{b\ge0:H_v(b)\ge u\}.
\end{equation}
The sample in~\eqref{eq:ratio-quantile} is zero if and only if $U\le H_v(0)$.
Here $H_v(0)=\mathbb P(F_T=0\mid V_\tau=v)$ because $R_\tau=0$ exactly when $F_T=0$.
Under the absorbing boundary condition, this is the conditional probability that the forward price has reached zero by $T$.
Under the reflecting boundary condition, the conditional distribution of $F_T$ has no atom at zero, so $H_v(0)=0$.

We evaluate $H_v(b)$ through its complement, $1-H_v(b)=\mathbb P(R_\tau>b\mid V_\tau=v)$.
For $b\ge0$, this event includes only positive values of $R_\tau$, and at $b=0$ subtracting its conditional probability from one gives the mass at zero.

Let $g_{0,\tau}$ denote the normal density of $V_\tau$ from Section~\ref{sec:sample-vol}.
To obtain the conditional probability above, we also need the density of $V_\tau$ restricted to the event $\{R_\tau>b\}$.
For $r>0$, let $\mathbb P_r$ denote the law of $(R,V)$ starting from $(r,0)$.
For any scaled time $s>0$, define $h_0(s,b,v;r)$ by
\begin{align*}
  h_0(s,b,v;r)\,dv&=\mathbb P_r(R_s>b,\,V_s\in dv).
\end{align*}
At maturity, this restricted density is $h_0(b,v)=h_0(\tau,b,v;R_0)$.
For any Borel set $A\subseteq\mathbb R$, conditioning on $V_\tau$ gives
\begin{align*}
  \int_A h_0(b,v)\,dv
  &=\mathbb P(R_\tau>b,\,V_\tau\in A)
  =\int_A [1-H_v(b)]g_{0,\tau}(v)\,dv.
\end{align*}
Since the integrals agree for every $A$ and $g_{0,\tau}$ is strictly positive, a version of the conditional CDF is
\begin{equation}\label{eq:untilted-ratio}
  H_v(b)=1-\frac{h_0(b,v)}{g_{0,\tau}(v)}.
\end{equation}

When $v$ lies far in either tail of the distribution of $V_\tau$, the denominator $g_{0,\tau}(v)$ in~\eqref{eq:untilted-ratio} is small.
An absolute error of size $\varepsilon$ in the numerator $h_0(b,v)$ then contributes an absolute error of size $\varepsilon/g_{0,\tau}(v)$ to $H_v(b)$.
Following \citet[Appendix~A.5]{bates2006}, we introduce an exponential tilt so that we can center the normal distribution of $V_\tau$ at the value $v$ generated in Step~1.
Proposition~\ref{prop:tilt} shows that the tilted densities give the same ratio in~\eqref{eq:untilted-ratio}.

Fix $a\in\mathbb R$.
At each finite scaled time $s>0$, define the tilted probability measure $\mathbb Q^a$ on $\mathcal F_{s/\nu^2}$ by
\begin{equation}\label{eq:vol-tilt}
  \left.\frac{d\mathbb Q^a}{d\mathbb P}\right|_{\mathcal F_{s/\nu^2}}
  =\frac{e^{aV_s}}{\mathbb E_{\mathbb P}[e^{aV_s}]}
  =\exp\!\left(aV_s-\tfrac12a(a-1)s\right).
\end{equation}
Since $V_s=B_s^{(2)}-s/2$, the weight in~\eqref{eq:vol-tilt} is the mean-one martingale $\exp(aB_s^{(2)}-a^2s/2)$.

Let $\mathbb Q^a_r$ denote the law of $(R,V)$ under $\mathbb Q^a$ starting from $(r,0)$.
As with $h_0$, define the density of $V_s$ restricted to $\{R_s>b\}$ by
\begin{align*}
  h_a(s,b,v;r)\,dv&=\mathbb Q^a_r(R_s>b,\,V_s\in dv).
\end{align*}
At maturity we write $h_a(b,v)=h_a(\tau,b,v;R_0)$.
When $a=0$, the weight in~\eqref{eq:vol-tilt} is one and this definition recovers $h_0$.
Let $g_{a,\tau}$ denote the marginal density of $V_\tau$ under $\mathbb Q^a$.
Multiplying the original normal density $g_{0,\tau}$ by the weight in~\eqref{eq:vol-tilt} at $s=\tau$ and completing the square gives
\begin{equation}\label{eq:tilted-normal}
  g_{a,\tau}(v)=e^{av-a(a-1)\tau/2}g_{0,\tau}(v)
  =\frac{1}{\sqrt{2\pi\tau}}\exp\!\left(-\frac{[v-(a-1/2)\tau]^2}{2\tau}\right).
\end{equation}
The tilt shifts the mean of $V_\tau$ from $-\tau/2$ to $-\tau/2+a\tau=(a-1/2)\tau$ and preserves its variance $\tau$.

\begin{proposition}\phantomsection\label{prop:tilt}
Under either boundary condition, exponential tilting preserves the conditional distribution of $R_\tau$ given $V_\tau=v$.
For the continuous versions of $h_a(b,\cdot)$ and the corresponding CDF $H_v$ in~\eqref{eq:untilted-ratio}, the following identity holds for all $a,v\in\mathbb R$ and $b\ge0$.
\begin{equation}\label{eq:tilted-ratio}
  \frac{h_a(b,v)}{g_{a,\tau}(v)}
  =\frac{h_0(b,v)}{g_{0,\tau}(v)}
  =1-H_v(b).
\end{equation}
\end{proposition}
At $V_\tau=v$, the weight in~\eqref{eq:vol-tilt} is $e^{av-a(a-1)\tau/2}$ regardless of the value of $R_\tau$.
This factor multiplies both the restricted density $h_0(b,v)$ and the marginal density $g_{0,\tau}(v)$, so it cancels in their ratio (see \ref{app:conditional-tilt} for the proof).

Proposition~\ref{prop:tilt} shows that the ratio in~\eqref{eq:tilted-ratio} is independent of $a$, so we may choose $a$ after Step~1 generates $v$.
For this fixed $v$,~\eqref{eq:tilted-normal} shows that the denominator $g_{a,\tau}(v)$ is maximized over $a$ when the tilted mean $(a-1/2)\tau$ equals $v$.
We therefore choose
\begin{equation}\label{eq:choice-of-tilt}
  a=\tfrac12+v/\tau.
\end{equation}
With this choice, $g_{a,\tau}(v)=1/\sqrt{2\pi\tau}$, so~\eqref{eq:tilted-ratio} gives $H_v(b)=1-\sqrt{2\pi\tau}\,h_a(b,v)$.
We next derive a formula for the restricted density $h_a(b,v)$.

\subsubsection{The Fourier--Laplace Transform \texorpdfstring{$\mathcal U_a$}{U\_a} of \texorpdfstring{$h_a$}{h\_a}}\label{sec:fl-tail}

To compute $h_a(b,v)=h_a(\tau,b,v;R_0)$, we keep $a$ and $b$ fixed and let the time horizon $s$ and the starting ratio $r$ vary.
We can then derive a differential equation in $s$ and $r$ for the Fourier transform of $h_a$ and obtain its initial condition directly from the starting state $(r,0)$.
For each $s>0$ and $r>0$, $h_a(s,b,v;r)\,dv$ is a finite measure on $\mathbb R$ with total mass $\mathbb Q^a_r(R_s>b)$.
Its Fourier transform $\chi_a$ with respect to $v$ is
\begin{equation}\label{eq:chi}
  \chi_a(s,b,\xi;r)=\int_{\mathbb R}e^{i\xi v}h_a(s,b,v;r)\,dv
  =\mathbb E^a_r\!\left[e^{i\xi V_s}\mathbf 1_{\{R_s>b\}}\right],
  \qquad \xi\in\mathbb R .
\end{equation}
In particular, $\chi_a(s,b,0;r)=\mathbb Q^a_r(R_s>b)$.

Define $\delta_a(\xi)=-\xi^2/2+i\xi(a-1/2)$.\footnote{%
The function $\delta_a$ is the characteristic exponent of $V$ under $\mathbb Q^a$, i.e., $\mathbb E^a[e^{i\xi V_s}]=e^{s\delta_a(\xi)}$.}
For each fixed $\xi$, the transform $\chi_a$ in~\eqref{eq:chi} satisfies the following partial differential equation (PDE) for $s>0$ and $r>0$.
\begin{equation}\label{eq:chi-pde}
  \frac{\partial\chi_a}{\partial s}
  =\frac{1-2\rho r+r^2}{2}\,\frac{\partial^2\chi_a}{\partial r^2}
  +\left[(1-a-i\xi)(r-\rho)-\frac{\beta}{2(1-\beta)r}\right]\frac{\partial\chi_a}{\partial r}
  +\delta_a(\xi)\chi_a .
\end{equation}
Since $(R_0,V_0)=(r,0)$ under $\mathbb Q^a_r$, evaluating the expectation in~\eqref{eq:chi} at $s=0$ gives the initial condition
\begin{equation}\label{eq:chi-initial}
  \chi_a(0,b,\xi;r)=\mathbf 1_{\{r>b\}}.
\end{equation}

Since the coefficients in~\eqref{eq:chi-pde} do not depend on $s$, we can take the Laplace transform of $\chi_a$ with respect to $s$ to reduce the PDE to a linear ODE in the starting ratio $r$.
For each complex $\Lambda$ with $\operatorname{Re}\Lambda>0$, the Laplace transform $\mathcal U_a$ of $\chi_a$ is
\begin{equation}\label{eq:laplace-chi}
  \mathcal U_a(\Lambda,\xi;b,r)
  =\int_0^\infty e^{-\Lambda s}\chi_a(s,b,\xi;r)\,ds .
\end{equation}
For $r\ne b$, the initial condition~\eqref{eq:chi-initial} gives $\Lambda\mathcal U_a-\mathbf 1_{\{r>b\}}$ as the Laplace transform of $\partial\chi_a/\partial s$.
It follows from~\eqref{eq:chi-pde} that $\mathcal U_a$ satisfies the linear ODE
\begin{equation}\label{eq:tail-ode}
  (\Lambda-\delta_a(\xi))\mathcal U_a
  -\frac{1-2\rho r+r^2}{2}\,\mathcal U_a''
  -\left[(1-a-i\xi)(r-\rho)-\frac{\beta}{2(1-\beta)r}\right]\mathcal U_a'
  =\mathbf 1_{\{r>b\}} .
\end{equation}
Here primes denote derivatives with respect to the starting ratio $r$.
Substituting~\eqref{eq:chi} into~\eqref{eq:laplace-chi} shows that $\mathcal U_a$ is the Laplace transform in $s$ of $\chi_a$, the Fourier transform of $h_a$ in $v$.
We therefore call $\mathcal U_a$ the Fourier--Laplace transform of $h_a$.

\begin{definition}\label{def:fl-tail}
Fix $a\in\mathbb R$, $b\ge0$, and $r>0$.
For $\xi\in\mathbb R$ and $\Lambda\in\mathbb C$ with $\operatorname{Re}\Lambda>0$, the Fourier--Laplace transform of $h_a$ is
\begin{align*}
  \mathcal U_a(\Lambda,\xi;b,r)
  &=\int_0^\infty e^{-\Lambda s}
  \left(\int_{\mathbb R}e^{i\xi v}h_a(s,b,v;r)\,dv\right)\,ds .
\end{align*}
\end{definition}
Since $\int_{\mathbb R}h_a(s,b,v;r)\,dv=\mathbb Q_r^a(R_s>b)\le1$, the double integral in Definition~\ref{def:fl-tail} converges absolutely and $|\mathcal U_a(\Lambda,\xi;b,r)|\le\int_0^\infty e^{-s\operatorname{Re}\Lambda}\,ds=1/\operatorname{Re}\Lambda$ for every $r>0$.

With $a$, $\Lambda$, $\xi$, and $b$ fixed, the solution $\mathcal U_a(r)=\mathcal U_a(\Lambda,\xi;b,r)$ of~\eqref{eq:tail-ode} is therefore bounded as $r\to\infty$.
At $r=0$, it satisfies
\begin{equation*}
  \begin{aligned}
    \lim_{r\downarrow0}\mathcal U_a(r)&=0
    &&\text{under the absorbing boundary condition } (0\le\beta<1),\\
    \lim_{r\downarrow0}r^{-\beta/(1-\beta)}\mathcal U_a'(r)&=0
    &&\text{under the reflecting boundary condition } (0\le\beta<1/2).
  \end{aligned}
\end{equation*}
For $b>0$, the solutions of~\eqref{eq:tail-ode} on $(0,b)$ and $(b,\infty)$ satisfy the matching conditions
\begin{align*}
  \mathcal U_a(b^-)&=\mathcal U_a(b^+),\qquad
  \mathcal U_a'(b^-)=\mathcal U_a'(b^+).
\end{align*}
For $b=0$, the right-hand side of~\eqref{eq:tail-ode} equals one throughout $(0,\infty)$, so only the endpoint conditions are needed.
\ref{app:backward-fourier} derives~\eqref{eq:chi-pde} and~\eqref{eq:tail-ode}.

\subsubsection{Solving the ODE for \texorpdfstring{$\mathcal U_a$}{U\_a}}\label{sec:solve-tail-ode}

For $b>0$, the right-hand side of~\eqref{eq:tail-ode} is zero on $(0,b)$ and one on $(b,\infty)$.
On $(b,\infty)$, the constant $1/(\Lambda-\delta_a(\xi))$ is a particular solution.
The boundary condition at zero and boundedness at infinity then give
\begin{equation}\label{eq:tail-branches}
  \mathcal U_a(r)=
  \begin{cases}
    c_0u_0(r), & 0<r<b,\\[4pt]
    \displaystyle\frac{1}{\Lambda-\delta_a(\xi)}+c_\infty u_\infty(r), & r>b,
  \end{cases}
\end{equation}
where $u_0$ and $u_\infty$ are nonzero solutions of the homogeneous ODE
\begin{align*}
  (\Lambda-\delta_a(\xi))u(r)
  -\frac{1-2\rho r+r^2}{2}\,u''(r)
  -\left[(1-a-i\xi)(r-\rho)-\frac{\beta}{2(1-\beta)r}\right]u'(r)
  &=0,\qquad 0<r<\infty.
\end{align*}
At zero, $u_0(0)=0$ under the absorbing boundary condition and $\lim_{r\downarrow0}r^{-\beta/(1-\beta)}u_0'(r)=0$ under the reflecting boundary condition.
At infinity, $u_\infty$ satisfies $\lim_{r\to\infty}u_\infty(r)=0$.
The matching conditions at $r=b$ determine $c_0$ and $c_\infty$.
Proposition~\ref{prop:endpoint-series} gives convergent series for $u_0$ and $u_\infty$.

\begin{proposition}\phantomsection\label{prop:endpoint-series}
Suppose $|\rho|<1$, $a,\xi\in\mathbb R$, and $\operatorname{Re}\Lambda>0$.
Set $\theta=1/(1-\beta)$ under the absorbing boundary condition ($0\le\beta<1$) and $\theta=0$ under the reflecting boundary condition ($0\le\beta<1/2$).
Let $m_\pm=a+i\xi-\tfrac12\pm\sqrt{(a-\tfrac12)^2+2\Lambda}$, where the square root has positive real part.
Then $u_0$ and $u_\infty$ have the series representations
\begin{equation}\label{eq:endpoint-series}
  u_0(r)=r^\theta\sum_{j=0}^\infty A_jr^j \quad (0<r<1),\qquad
  u_\infty(r)=r^{m_-}\sum_{j=0}^\infty C_jr^{-j} \quad (r>1).
\end{equation}
The first coefficients are
\begin{align*}
  A_0&=C_0=1,\qquad
  A_1=\frac{2\rho\theta(\theta-a-i\xi)}{1+\theta},\qquad
  C_1=-\rho m_-.
\end{align*}
For $j\ge2$, the remaining coefficients are determined by
\begin{equation}\label{eq:endpoint-recurrences}
  \begin{aligned}
    (\theta+j)\left(\theta+j-\frac{1}{1-\beta}\right)A_j
    &= 2\rho(\theta+j-1)(\theta+j-1-a-i\xi)A_{j-1}\\
    &\quad -(\theta+j-2-m_-)(\theta+j-2-m_+)A_{j-2},\\
    j(j+m_+-m_-)C_j
    &= 2\rho(m_--j+1)(m_--j+1-a-i\xi)C_{j-1}\\
    &\quad -(m_--j+2)\left(m_--j+2-\frac{1}{1-\beta}\right)C_{j-2}.
  \end{aligned}
\end{equation}
Both series converge absolutely on the intervals given in~\eqref{eq:endpoint-series}.
Each series determines its solution at every $r>0$ by analytic continuation along the positive real axis.
\end{proposition}

\begin{corollary}\phantomsection\label{cor:endpoint-truncation}
For $0<q<1$, let $M_0(q)$ and $M_\infty(q)$ be the constants defined in~\eqref{eq:endpoint-majorant} of \ref{app:endpoint-truncation}.
These constants satisfy $q^j|A_j|\le M_0(q)$ and $q^j|C_j|\le M_\infty(q)$ for every $j\ge0$.
For~$n\ge1$, the errors from retaining the terms $j=0,\ldots,n-1$ in~\eqref{eq:endpoint-series} satisfy
\begin{equation}\label{eq:endpoint-truncation}
  \begin{aligned}
    \left|u_0(r)-r^\theta\sum_{j=0}^{n-1}A_jr^j\right|
    &\le r^\theta M_0(q)\frac{(r/q)^n}{1-r/q},
    &&0<r<q<1,\\
    \left|u_\infty(r)-r^{m_-}\sum_{j=0}^{n-1}C_jr^{-j}\right|
    &\le r^{\operatorname{Re}m_-}M_\infty(q)\frac{(rq)^{-n}}{1-(rq)^{-1}},
    &&0<1/r<q<1.
  \end{aligned}
\end{equation}
\end{corollary}
A choice satisfying the restrictions in~\eqref{eq:endpoint-truncation} is $q=(1+r)/2$ for $u_0$ and $q=(1+1/r)/2$ for $u_\infty$.
For an absolute tolerance $\varepsilon>0$, choose the smallest integer $n\ge1$ satisfying the corresponding inequality
\begin{equation*}
  \begin{aligned}
    n &\ge \frac{\log\!\bigl(r^\theta M_0(q)/[\varepsilon(1-r/q)]\bigr)}
    {\log(q/r)} &&\text{for }u_0,\\
    n &\ge \frac{\log\!\bigl(r^{\operatorname{Re}m_-} M_\infty(q)/
    [\varepsilon(1-(rq)^{-1})]\bigr)}
    {\log(rq)} &&\text{for }u_\infty.
  \end{aligned}
\end{equation*}
With this choice, the corresponding bound in~\eqref{eq:endpoint-truncation} is at most $\varepsilon$.

The bounds in~\eqref{eq:endpoint-truncation} require $r<1$ for $u_0$ and $r>1$ for $u_\infty$.
To evaluate $u_0(1)$ and $u_\infty(1)$, we continue each solution from within its series interval by Taylor expansion and bound the error using~\eqref{eq:ordinary-taylor-error} in \ref{app:endpoint-truncation}.

\begin{samepage}
Matching the values and first derivatives of the two branches in~\eqref{eq:tail-branches} at $r=b$ gives
\begin{align*}
  c_0u_0(b)&=\frac{1}{\Lambda-\delta_a(\xi)}+c_\infty u_\infty(b),
  \qquad c_0u_0'(b)=c_\infty u_\infty'(b).
\end{align*}
The Wronskian $W(b)=u_0(b)u_\infty'(b)-u_0'(b)u_\infty(b)$ is nonzero for $b>0$, as shown in \ref{app:ode-matching}.
Substituting the resulting $c_0$ and $c_\infty$ into~\eqref{eq:tail-branches} gives the solution of~\eqref{eq:tail-ode}.
\begin{equation}\label{eq:tail-matched}
  \mathcal U_a(\Lambda,\xi;b,r)=\frac{1}{\Lambda-\delta_a(\xi)}
  \begin{cases}
    \displaystyle\frac{u_\infty'(b)u_0(r)}{W(b)}, & 0<r\le b,\\[6pt]
    \displaystyle 1+\frac{u_0'(b)u_\infty(r)}{W(b)}, & r>b.
  \end{cases}
\end{equation}
\end{samepage}

When $b=0$, the right-hand side of~\eqref{eq:tail-ode} equals one for every $r>0$, so there are no branches to match.
The constant particular solution $1/(\Lambda-\delta_a(\xi))$ is bounded at infinity and satisfies the reflecting boundary condition at zero because its derivative is zero.
Under the absorbing boundary condition, the solution must vanish at zero.
Adding $c_\infty u_\infty(r)$ to the particular solution preserves boundedness at infinity because $u_\infty(r)\to0$ as $r\to\infty$.
The condition at zero therefore gives
\begin{align*}
  \frac{1}{\Lambda-\delta_a(\xi)}+c_\infty u_\infty(0)&=0,
  \qquad c_\infty=-\frac{1}{(\Lambda-\delta_a(\xi))u_\infty(0)}.
\end{align*}
Here $u_\infty(0)=\lim_{r\downarrow0}u_\infty(r)$ is finite and nonzero, as shown in \ref{app:ode-matching}.
Combining the two cases gives
\begin{equation}\label{eq:tail-at-zero}
  \mathcal U_a(\Lambda,\xi;0,r)=\frac{1}{\Lambda-\delta_a(\xi)}
  \begin{cases}
    \displaystyle 1-\frac{u_\infty(r)}{u_\infty(0)}, & \text{under the absorbing boundary condition},\\[6pt]
    1, & \text{under the reflecting boundary condition}.
  \end{cases}
\end{equation}

\begin{remark}
Under the absorbing boundary condition, the homogeneous part of~\eqref{eq:tail-ode} is equivalent to the homogeneous ODE studied by \citet[Section~3]{islah2011}.
Islah uses its solutions to derive the moment generating function of the log price, while we use the corresponding solutions under the absorbing and reflecting boundary conditions to obtain $\mathcal U_a$, the transform needed to compute the conditional CDF $H_v(b)$.
\end{remark}

For fixed $a$ and $b$, set $r=R_0$ in~\eqref{eq:tail-matched} if $b>0$ or in~\eqref{eq:tail-at-zero} if $b=0$.
For each fixed Fourier frequency $\xi$, we invert the Laplace transform in~\eqref{eq:laplace-chi} with respect to $\Lambda$ and evaluate at $s=\tau$ to obtain
\begin{align*}
  \chi_a(\tau,b,\xi;R_0)
  &=\lim_{Y\to\infty}\frac{1}{2\pi i}
  \int_{\gamma-iY}^{\gamma+iY} e^{\Lambda\tau}
  \mathcal U_a(\Lambda,\xi;b,R_0)\,d\Lambda,\qquad \gamma>0.
\end{align*}
Fourier inversion of~\eqref{eq:chi} in $\xi$ then gives
\begin{equation}\label{eq:invert-fourier-tail}
  h_a(b,v)=\frac1\pi\int_0^\infty
  \operatorname{Re}\!\left[e^{-i\xi v}\chi_a(\tau,b,\xi;R_0)\right]\,d\xi .
\end{equation}
With $h_a(b,v)$ from~\eqref{eq:invert-fourier-tail} and $g_{a,\tau}(v)$ from~\eqref{eq:tilted-normal}, \eqref{eq:tilted-ratio} gives the conditional CDF $H_v(b)=1-h_a(b,v)/g_{a,\tau}(v)$ required in~\eqref{eq:ratio-quantile}.

\subsection{Recovering \texorpdfstring{$(F_T,\alpha_T)$}{(FT, alphaT)} from \texorpdfstring{$(R_\tau,V_\tau)$}{(R-tau, V-tau)}}

Steps~1 and~2 give $V_\tau$ and $R_\tau$.
Inverting~\eqref{eq:sabr-time-scale} and~\eqref{eq:sabr-variables} at $s=\tau$ gives $t=\tau/\nu^2=T$ and
\begin{equation}\label{eq:recover-sabr}
  \alpha_T=\alpha_0 e^{V_\tau},\qquad
  F_T=\left(\frac{(1-\beta)\alpha_T R_\tau}{\nu}\right)^{1/(1-\beta)}.
\end{equation}
The resulting pair $(F_T,\alpha_T)$ has the required joint distribution.

\section{Error Analysis}\label{sec:error-analysis}

To compute the conditional quantile $H_v^{-1}(U)$ in~\eqref{eq:ratio-quantile}, Step~2 evaluates $H_v(b)$ by numerical Laplace and Fourier inversion.
We bound the absolute CDF error uniformly over $b\ge0$ so that the bound applies at every threshold used to locate the quantile.
Under the absorbing boundary condition, this gives a bound on the probability of an incorrect decision about whether to return zero.
Under either boundary condition, we obtain lower and upper bounds for the computed quantile.

\subsection{Numerical inversion of the transforms}

For each Fourier frequency $\xi$ in~\eqref{eq:invert-fourier-tail}, we use Euler inversion of the Laplace transform $\mathcal U_a$ in~\eqref{eq:laplace-chi} to approximate $\chi_a(\tau,b,\xi;R_0)$ \citep{abateWhitt1992}.
For a damping parameter $A>0$ and integers $n,m\ge1$, the Laplace nodes are $\Lambda_\ell=A/(2\tau)+i\pi\ell/\tau$ for $|\ell|\le n+m$.
At each node, let $\widehat{\mathcal U}_a(\Lambda_\ell,\xi;b,R_0)$ denote the value computed from~\eqref{eq:tail-matched} for $b>0$ or from~\eqref{eq:tail-at-zero} for $b=0$.
For $k=0,\ldots,m$, we form the partial sum over $|\ell|\le n+k$.
Averaging these $m+1$ partial sums with binomial weights gives
\begin{equation}\label{eq:euler-chi}
  \widehat\chi_a(\tau,b,\xi;R_0)
  =\frac{e^{A/2}}{2\tau}
  \sum_{k=0}^{m}\frac{\binom{m}{k}}{2^m}
  \sum_{\ell=-(n+k)}^{n+k}(-1)^\ell
  \widehat{\mathcal U}_a(\Lambda_\ell,\xi;b,R_0).
\end{equation}

On a Fourier grid with spacing $\Delta_\xi>0$ and $N_1\ge2$ points, we use~\eqref{eq:euler-chi} to compute $\widehat\chi_a(\tau,b,\xi_j;R_0)$ at the frequencies $\xi_j=(j-1)\Delta_\xi$, $j=1,\ldots,N_1$.
To approximate $h_a(b,v)$, we truncate the integral in~\eqref{eq:invert-fourier-tail} at the cutoff $K=\xi_{N_1}=(N_1-1)\Delta_\xi$ and apply the trapezoidal rule on $[0,K]$ using these values.
Substituting this approximation into~\eqref{eq:tilted-ratio} gives
\begin{equation}\label{eq:numerical-conditional-cdf}
  \widehat H_v(b)
  =1-\frac{\Delta_\xi}{\pi g_{a,\tau}(v)}
  \operatorname{Re}\!\left[
  \sideset{}{'}\sum_{j=1}^{N_1}
  e^{-i\xi_j v}\widehat\chi_a(\tau,b,\xi_j;R_0)\right].
\end{equation}
The prime assigns weight $1/2$ to the terms at $\xi_1=0$ and $\xi_{N_1}=K$ and weight $1$ to each interior term.

\subsection{A uniform error bound for the conditional distribution}

For a fixed tilt $a$, the factor $1/g_{a,\tau}(v)$ in~\eqref{eq:numerical-conditional-cdf} is bounded on any compact interval of conditioning values $v$.
Proposition~\ref{prop:conditional-cdf-error} bounds $|\widehat H_v(b)-H_v(b)|$ uniformly over such an interval and all $b\ge0$.
The bound depends on the Fourier grid spacing and cutoff, the Laplace inversion parameters, and the number of series terms retained when evaluating $\mathcal U_a$.

\begin{proposition}\phantomsection\label{prop:conditional-cdf-error}
Fix $R_0>0$, $\tau>0$, $\rho\in(-1,1)$, and a tilt $a\in\mathbb R$.
At zero, impose either the absorbing boundary condition ($0\le\beta<1$) or the reflecting boundary condition ($0\le\beta<1/2$).
Let $\mathcal V\subset\mathbb R$ be a compact interval of conditioning values.
Write $\bar{M}=\max_{v\in\mathcal V}|v-(a-1/2)\tau|$ for the maximum distance from a value in $\mathcal V$ to the tilted mean in~\eqref{eq:tilted-normal}.

Choose a Fourier spacing $0<\Delta_\xi\le1$ with $\bar{M}\Delta_\xi\le\pi/2$.
Then choose an integer $N_1\ge2$ so that the cutoff $K=(N_1-1)\Delta_\xi$ satisfies $K\ge H$, where $H$ and $\kappa$ are defined in \ref{app:error-fourier}.
For Laplace inversion in~\eqref{eq:euler-chi}, choose an integer $n\ge2$ and set $m=n$ and $A=2\log n$.
The resulting grid $\mathcal G$ consists of the $N_1(4n+1)$ pairs $(\Lambda_\ell,\xi_j)$ with $|\ell|\le2n$ and $1\le j\le N_1$.
Use exact arithmetic throughout.
At each grid point, evaluate $\mathcal U_a$ as in \ref{app:error-nodes}, retaining the terms indexed from $0$ to $d-1$ in each endpoint series and each Taylor expansion.

For each grid $\mathcal G$, \ref{app:error-nodes} gives a computable constant $C_{\mathcal G}>0$ and a computable integer $d_{\mathcal G}\ge2$.
For every integer $d\ge d_{\mathcal G}$, the absolute error in evaluating $\mathcal U_a$ is at most $C_{\mathcal G}2^{-d}$ at every grid point and for all $b\ge0$.
The resulting error in the conditional CDF satisfies
\begin{equation}\label{eq:uniform-cdf-error}
  \sup_{v\in\mathcal V}\sup_{b\ge0}|\widehat H_v(b)-H_v(b)|
  \le C\left[
  \underbrace{e^{-\pi^2/(\tau\Delta_\xi^2)}+e^{-\kappa K}}_{\text{Fourier inversion}}
  +\underbrace{\frac{K}{n^2}}_{\text{Laplace inversion}}
  +\underbrace{K n^2 C_{\mathcal G}2^{-d}}_{\text{ODE series truncation}}\right].
\end{equation}
The constant $C$ is independent of $\mathcal G$ and can be computed from $R_0,\tau,\rho,\beta,a$ and $\mathcal V$ using~\eqref{eq:explicit-cdf-constant}.
\end{proposition}

When $a$ is chosen for a single $v$ by~\eqref{eq:choice-of-tilt}, we may take $\mathcal V=\{v\}$.
Increasing $n$ reduces the Laplace inversion term in~\eqref{eq:uniform-cdf-error} and increases the factor multiplying the error in $\mathcal U_a$.
For general $A,n,m$, the bound is given by~\eqref{eq:general-cdf-error} in \ref{app:error-nodes}.

\subsection{Error in the conditional quantile}

Fix $v\in\mathcal V$ and suppose that~\eqref{eq:uniform-cdf-error} gives $|\widehat H_v(b)-H_v(b)|\le\varepsilon$ for all $b\ge0$, where $0<\varepsilon<1/2$.
By~\eqref{eq:ratio-quantile}, $H_v^{-1}(U)\le b$ if and only if $U\le H_v(b)$.
For the numerical comparison, we use the same uniform random variable $U$ and test whether $U\le\widehat H_v(b)$.
Under the absorbing boundary condition, we obtain $\widehat H_v(0)$ by evaluating~\eqref{eq:numerical-conditional-cdf} at $b=0$ and clipping the result to $[0,1]$.
Under the reflecting boundary condition, $H_v(0)=0$, so we set $\widehat H_v(0)=0$.

\begin{corollary}\phantomsection\label{cor:conditional-quantile-error}
Under the absorbing boundary condition, given $V_\tau=v$, the tests $U\le H_v(0)$ and $U\le\widehat H_v(0)$ disagree with probability $|\widehat H_v(0)-H_v(0)|\le\varepsilon$.

Under either boundary condition, set $L=B=0$ if $U\le\widehat H_v(0)$.
Otherwise, take any $0\le L<B$ such that $\widehat H_v(L)<U\le\widehat H_v(B)$.
Let $\Delta=B-L$ denote the width of $[L,B]$.
If $\varepsilon<U<1-\varepsilon$, every estimate $\widehat R_\tau\in[L,B]$ satisfies
\begin{equation}\label{eq:conditional-quantile-error}
  H_v^{-1}(U-\varepsilon)-\Delta
  \le  \widehat R_\tau \le
  H_v^{-1}(U+\varepsilon)+\Delta .
\end{equation}
For the midpoint $\widehat R_\tau=(L+B)/2$, both bounds hold with $\Delta/2$ in place of $\Delta$.
\end{corollary}

In~\eqref{eq:conditional-quantile-error}, the effect of the CDF error $\varepsilon$ on the estimate depends on how much $H_v^{-1}$ varies between $U-\varepsilon$ and $U+\varepsilon$.
Given $V_\tau=v$, the quantile function $H_v^{-1}$ is continuous at $U$ with probability one.
If successive estimates use the same $U$ and both $\varepsilon$ and the interval width $\Delta$ tend to zero almost surely, the two bounds converge to $H_v^{-1}(U)$ and hence $\widehat R_\tau\to H_v^{-1}(U)$ almost surely under this conditional law (see \ref{app:conditional-quantile-error}).

\section{Efficient Inverse Transform Sampling}\label{sec:efficient-sampling}
\subsection{A Bisection Search for Conditional Quantiles}\label{sec:arxiv-bisection}

To simulate the value of $R_\tau$, we use inverse transform sampling.
Given $V_\tau =v$, we generate a uniform random variable $U$ on $(0,1)$ and a sample of $R_\tau$ is then given by the generalized inverse
\begin{align*}
  H_v^{-1}(U)&=\inf\{b\geq 0:H_v(b)\geq U\}.
\end{align*}
When $\beta<1$ and zero is specified as an absorbing boundary, the conditional distribution of $R_\tau$ has a positive probability mass $H_v(0)$ at zero.
We therefore return zero if $U\leq H_v(0)$.

Otherwise, we solve $H_v(b)=U$ for $b>0$ using a bisection search.
Start with an interval $[L,B]$ such that $H_v(L)<U\leq H_v(B)$.
At each step, choose a trial point $m$ at or near the midpoint of the interval.
If $H_v(m)<U$, replace $L$ by $m$; otherwise, replace $B$ by $m$.
In either case, the smaller interval still contains the desired solution $b$.
Repeat until the interval is sufficiently narrow. 

For each sample path, the bisection search evaluates $H_v(b)$ at several thresholds $b$.
At each threshold, Fourier transform inversion requires the values of $\chi_a(\tau,b,\xi_j;R_0)$ at $N_1$ frequencies $\{\xi_j\}_{j=1}^{N_1}$.
Each of these values is in turn obtained by Laplace transform inversion, which requires evaluating $\mathcal U_a(\Lambda_\ell,\xi_j;b,R_0)$ at $N_2$ points $\{\Lambda_\ell\}_{\ell=1}^{N_2}$ in the complex plane.
Thus, if the search takes $q$ steps per path on average, a direct implementation requires $MqN_1N_2$ evaluations of $\mathcal U_a$ for $M$ sample paths.
For a large sample size, the cumulative cost of these transform evaluations can be substantial.

\subsection{Evaluating the Conditional CDF with Fewer Laplace Inversions}

To address this computational concern, we develop a technique that achieves the same bisection search with substantially fewer evaluations of the Laplace transforms.
For simplicity, fix a tilting parameter $a$.
The key observation is that the Fourier coefficients $\chi_a(\tau,b,\xi_j;R_0)$ depend only on the CDF threshold $b$ and the inversion frequency points $\xi_j$, but not on the conditioning value $v$.
Thus, two paths that visit the same threshold $b$ can use the same Fourier coefficients, even if their conditioning values $v$ are different.

With this in mind, choose a common search interval $[b_{\min},b_{\max}]$ and equally spaced thresholds $b_1=b_{\min}<\cdots<b_J=b_{\max}$ with $J\geq 2$.
At each bisection trial, we choose a grid point nearest the midpoint of the current interval as the trial threshold.
We construct the following matrix of Fourier coefficients by numerical Laplace transform inversion
\begin{align*}
  \mathbf{C} &=
  \begin{pmatrix}
    \chi_a(\tau,b_1,\xi_1;R_0) & \cdots & \chi_a(\tau,b_1,\xi_{N_1};R_0) \\
    \vdots & \ddots & \vdots \\
    \chi_a(\tau,b_J,\xi_1;R_0) & \cdots & \chi_a(\tau,b_J,\xi_{N_1};R_0)
  \end{pmatrix}.
\end{align*}
Here, $\xi_j=(j-1)\Delta_\xi$ for $j=1,\ldots,N_1$, and $\Delta_\xi$ is the discretization step size for Fourier transform inversion.
The $i$th row of $\mathbf{C}$ contains all the Fourier coefficients needed to evaluate $H_v(b_i)$.
Applying the trapezoidal rule in~\eqref{eq:numerical-conditional-cdf}, with half weights at $\xi_1=0$ and $\xi_{N_1}=K$, gives
\begin{align*}
  H_v(b_i) &\approx H_v^{N_1, \Delta_\xi}(b_i) = 1-\frac{\Delta_\xi}{\pi g_{a,\tau}(v)} \operatorname{Re}\!\left[\sideset{}{'}\sum_{j=1}^{N_1} e^{-i\xi_j v} C_{ij}\right].
\end{align*}
For each path, the phase factors $e^{-i\xi_j v}$ and the density $g_{a,\tau}(v)$ are computed once.
Each bisection step then uses only the row corresponding to the trial threshold $b_i$ and does not require any further evaluations of the Laplace transform  $\mathcal U_a$. 

Once the interval is sufficiently narrow, we may simply return the midpoint of the interval, or the value estimated by interpolation using the nearby CDF values, such as the linear interpolation or the piecewise cubic Hermite interpolation (PCHIP).

To summarize, consider the same bisection searches on the same grid for $M$ sample paths, with an average of $q$ steps per path.
The direct implementation in Section~\ref{sec:arxiv-bisection} evaluates $\mathcal U_a$ at $N_1N_2$ points at each step, for a total of $MqN_1N_2$ evaluations.
With the proposed technique, these evaluations are performed once for each of the $J$ grid thresholds, for a total of $JN_1N_2$ evaluations (which is now independent of sample size $M$).
Thus, whenever $Mq>J$, precomputing $\mathbf{C}$ saves $(Mq-J)N_1N_2$ evaluations of $\mathcal U_a$.

Recall from Proposition~\ref{prop:tilt} that the conditional CDF $H_v(b)$ is theoretically independent of the tilting parameter $a$.
In practice, however, to improve the numerical stability of the density ratio in \eqref{eq:tilted-ratio}, we may adjust parameter $a$ according to the sample $v$ of $V_\tau$ to avoid dividing by a small value of $g_{a,\tau}(v)$ (e.g., when a draw of $V_\tau$ lies more than five standard deviations from its mean).
At the same time, we note that the Fourier coefficient matrix $\mathbf{C}$ also depends on $a$.
To retain the computational advantage described above while maintaining numerical stability, we suggest a simple way to choose the tilting parameter $a$.
In particular, we divide the range of $v$ values into $2N_a+1$ intervals, as illustrated below.
\begin{center}
\begin{tikzpicture}[x=2.05cm,y=1cm,font=\small,>=stealth]
  \definecolor{tiltmark}{RGB}{24,91,101}
  \fill[black!4] (-2.5,0) rectangle (2.5,.60);
  \fill[tiltmark!15] (-.5,0) rectangle (.5,.60);
  \foreach \x in {-2.5,-1.5,-.5,.5,1.5,2.5}
    \draw[black!50,thin] (\x,-.07) -- (\x,.60);
  \draw[<->,semithick] (-3.16,0) -- (3.16,0) node[right] {$v$};
  \foreach \x in {-2.82,2.82} \node at (\x,.29) {$\cdots$};
  \foreach \k in {-2,-1,0,1,2}{
    \node at (\k,.30) {$I_{\k}$};
    \fill[tiltmark] (\k,0) circle[radius=1.8pt];
    \ifnum\k=0
      \node[below=3pt] at (\k,0) {$v_0=-\tau/2$};
      \node[text=tiltmark] at (\k,-.71) {$a_0=0,\ \mathbf{C}_0$};
    \else
      \node[below=3pt] at (\k,0) {$v_{\k}$};
      \node[text=tiltmark] at (\k,-.71) {$a_{\k},\ \mathbf{C}_{a_{\k}}$};
    \fi
  }
  \foreach \x in {-.5,.5} \draw[black!50,thin] (\x,.68) -- (\x,.95);
  \draw[<->,thin] (-.49,.83) -- (.49,.83)
    node[midway,above=1pt] {$2\sqrt{\tau}$};
\end{tikzpicture}
\end{center}

For each interval $I_k$, we take its midpoint $v_k$ as the representative value and set its length to $2\sqrt{\tau}$ (twice the standard deviation of $V_\tau$).
A natural choice for the tilting parameter is to assign to each $I_k$ a common $a_k$ satisfying $(a_k-1/2)\tau=v_k$ so that the values of $v$ in $I_k$ are close to the mean of the tilted Gaussian density $g_{a_k,\tau}$.
All paths with $v\in I_k$ therefore use the same coefficient matrix $\mathbf{C}_{a_k}$, obtained by setting $a=a_k$ in $\mathbf{C}$.

In practical implementation, a highly conservative choice is to take $N_a=3$.
With $I_0$ centered at the mean $-\tau/2$ of $V_\tau$, the seven intervals $I_{-3},\ldots,I_3$ cover seven standard deviations on either side of the mean of the Gaussian density.
The probability that a draw falls outside these intervals is therefore approximately $2.56\times10^{-12}$.
Even with a huge sample size of $M=10^7$, a draw of $V_\tau$ outside these intervals would occur, on average, only once in about $39,000$ repetitions of the entire simulation.
Should such a draw occur, we simply use the tilting parameter of the nearest interval.

\section{Numerical Experiments}\label{sec:numerical-experiments}
In this section, we conduct numerical experiments to compare the proposed exact simulation method with other competing simulation methods for the SABR model.
To this end, we follow \citet{cai2017} to use the European call option prices from the finite difference method (FDM) as benchmark values.
All the computations are completed using Matlab 2020b on a personal laptop with a 5.4 GHz processor and 16 GB of RAM.

\subsection{Testing the Accuracy when \texorpdfstring{$\rho=0$}{rho = 0}}

This subsection is devoted to testing the accuracy of the proposed exact simulation method when the method of \citet{cai2017} is also exact.
To this end, we consider the three representative parameter settings in Table~\ref{tab:strike-parameters} (which are taken from Table 1 of \citet{cai2017}).
In the listed three market settings, the method of \citet{cai2017} is expected to be highly accurate because the conditional distribution of $F_t$ derived by \citet{islah2009} is exact for $\rho=0$. 

\begin{table}[htbp]
\centering
\caption{Parameter Settings for Testing the Accuracy of the Exact Simulation Method}\label{tab:strike-parameters}
\small
\begin{tabular*}{\textwidth}{@{\extracolsep{\fill}}lccccccc@{}}
\toprule
Case number & $F_0$ & Range of $K$ & $T$ & $\rho$ & $\beta$ & $\nu$ & $\alpha_0$ \\
\midrule
I.A (Interest rate market) & 0.05 & $[0.045, 0.055]$ & 1 & 0 & 0.55 & 0.03 & 0.20 \\
I.B (Foreign exchange market) & 1.10 & $[1.00, 1.20]$ & 1 & 0 & 0.70 & 0.10 & 0.20 \\
I.C (Equity derivatives market) & 100 & $[90, 110]$ & 1 & 0 & 0.60 & 0.20 & 0.30 \\
\bottomrule
\end{tabular*}
\end{table}

Table~\ref{tab:strike-prices} gives European call option prices obtained by the proposed exact simulation method, the method of \citet{cai2017}, and the FDM.
In this example, we use an extremely large sample size ($10,240,000$) to simulate the option prices.
This results in very small standard errors (at the level of the fifth significant digit of the option prices).
However, we can still observe that all the FDM benchmarks lie within the 95\% confidence intervals obtained by both simulation methods.
This coincides with the fact that both their method (for $\rho=0$) and the proposed method are exact.
Furthermore, we note that although the two methods follow different simulation frameworks, the standard errors of their estimates are nearly identical.

\begin{table}[p]
\centering
\caption{Testing the Accuracy of the Proposed Simulation Method When the Simulation Method of \citet{cai2017} is Exact ($\rho=0$)}\label{tab:strike-prices}
\footnotesize
\setlength{\tabcolsep}{2.5pt}
\renewcommand{\arraystretch}{0.94}
\begin{tabular*}{\textwidth}{@{\extracolsep{\fill}}cccccccc@{}}
\toprule
 &    & \multicolumn{3}{c}{Our method} & \multicolumn{3}{c}{Method of Cai et al.}\\
\cmidrule(lr){3-5}\cmidrule(l){6-8}
$K$ & FDM benchmark & Price & Std.\ err. & 95\% confidence interval &
Price & Std.\ err. & 95\% confidence interval\\
\midrule
\addlinespace[3pt]
\multicolumn{8}{c}{Prices of European call options in the interest rate market (Case I.A)}\\
0.045 & 0.01725 & 0.01726 & $9.18\mathrm{E}{-}06$ & $[0.01724, 0.01728]$ & 0.01727 & $9.19\mathrm{E}{-}06$ & $[0.01725, 0.01728]$ \\
0.046 & 0.01679 & 0.01680 & $9.08\mathrm{E}{-}06$ & $[0.01678, 0.01682]$ & 0.01681 & $9.09\mathrm{E}{-}06$ & $[0.01679, 0.01682]$ \\
0.047 & 0.01634 & 0.01635 & $8.99\mathrm{E}{-}06$ & $[0.01633, 0.01637]$ & 0.01636 & $8.99\mathrm{E}{-}06$ & $[0.01634, 0.01637]$ \\
0.048 & 0.01590 & 0.01591 & $8.89\mathrm{E}{-}06$ & $[0.01589, 0.01593]$ & 0.01592 & $8.89\mathrm{E}{-}06$ & $[0.01590, 0.01593]$ \\
0.049 & 0.01547 & 0.01548 & $8.79\mathrm{E}{-}06$ & $[0.01546, 0.01550]$ & 0.01549 & $8.79\mathrm{E}{-}06$ & $[0.01547, 0.01550]$ \\
0.050 & 0.01505 & 0.01506 & $8.69\mathrm{E}{-}06$ & $[0.01504, 0.01508]$ & 0.01507 & $8.69\mathrm{E}{-}06$ & $[0.01505, 0.01509]$ \\
0.051 & 0.01464 & 0.01465 & $8.59\mathrm{E}{-}06$ & $[0.01463, 0.01467]$ & 0.01466 & $8.60\mathrm{E}{-}06$ & $[0.01464, 0.01468]$ \\
0.052 & 0.01424 & 0.01425 & $8.49\mathrm{E}{-}06$ & $[0.01423, 0.01427]$ & 0.01426 & $8.50\mathrm{E}{-}06$ & $[0.01424, 0.01427]$ \\
0.053 & 0.01385 & 0.01386 & $8.39\mathrm{E}{-}06$ & $[0.01384, 0.01388]$ & 0.01387 & $8.40\mathrm{E}{-}06$ & $[0.01385, 0.01388]$ \\
0.054 & 0.01347 & 0.01348 & $8.29\mathrm{E}{-}06$ & $[0.01346, 0.01349]$ & 0.01349 & $8.30\mathrm{E}{-}06$ & $[0.01347, 0.01350]$ \\
0.055 & 0.01310 & 0.01310 & $8.19\mathrm{E}{-}06$ & $[0.01309, 0.01312]$ & 0.01311 & $8.20\mathrm{E}{-}06$ & $[0.01310, 0.01313]$ \\
\addlinespace[3pt]
\multicolumn{8}{c}{Prices of European call options in the foreign exchange market (Case I.B)}\\
1.00 & 0.14197 & 0.14203 & $5.22\mathrm{E}{-}05$ & $[0.14192, 0.14213]$ & 0.14188 & $5.21\mathrm{E}{-}05$ & $[0.14178, 0.14198]$ \\
1.02 & 0.12911 & 0.12917 & $5.03\mathrm{E}{-}05$ & $[0.12907, 0.12927]$ & 0.12903 & $5.03\mathrm{E}{-}05$ & $[0.12893, 0.12913]$ \\
1.04 & 0.11700 & 0.11706 & $4.84\mathrm{E}{-}05$ & $[0.11697, 0.11716]$ & 0.11693 & $4.84\mathrm{E}{-}05$ & $[0.11684, 0.11703]$ \\
1.06 & 0.10565 & 0.10571 & $4.64\mathrm{E}{-}05$ & $[0.10562, 0.10580]$ & 0.10559 & $4.64\mathrm{E}{-}05$ & $[0.10550, 0.10568]$ \\
1.08 & 0.09507 & 0.09512 & $4.44\mathrm{E}{-}05$ & $[0.09504, 0.09521]$ & 0.09500 & $4.44\mathrm{E}{-}05$ & $[0.09492, 0.09509]$ \\
1.10 & 0.08523 & 0.08529 & $4.23\mathrm{E}{-}05$ & $[0.08520, 0.08537]$ & 0.08518 & $4.23\mathrm{E}{-}05$ & $[0.08509, 0.08526]$ \\
1.12 & 0.07615 & 0.07620 & $4.03\mathrm{E}{-}05$ & $[0.07612, 0.07627]$ & 0.07609 & $4.02\mathrm{E}{-}05$ & $[0.07601, 0.07617]$ \\
1.14 & 0.06779 & 0.06783 & $3.82\mathrm{E}{-}05$ & $[0.06776, 0.06791]$ & 0.06774 & $3.81\mathrm{E}{-}05$ & $[0.06766, 0.06781]$ \\
1.16 & 0.06013 & 0.06017 & $3.61\mathrm{E}{-}05$ & $[0.06010, 0.06024]$ & 0.06009 & $3.61\mathrm{E}{-}05$ & $[0.06002, 0.06016]$ \\
1.18 & 0.05316 & 0.05319 & $3.40\mathrm{E}{-}05$ & $[0.05313, 0.05326]$ & 0.05312 & $3.40\mathrm{E}{-}05$ & $[0.05305, 0.05318]$ \\
1.20 & 0.04683 & 0.04686 & $3.20\mathrm{E}{-}05$ & $[0.04680, 0.04692]$ & 0.04679 & $3.20\mathrm{E}{-}05$ & $[0.04673, 0.04685]$ \\
\addlinespace[3pt]
\multicolumn{8}{c}{Prices of European call options in the equity derivatives market (Case I.C)}\\
90 & 10.03078 & 10.03202 & $1.48\mathrm{E}{-}03$ & $[10.02912, 10.03492]$ & 10.02941 & $1.48\mathrm{E}{-}03$ & $[10.02652, 10.03230]$ \\
92 & 8.08958 & 8.09073 & $1.44\mathrm{E}{-}03$ & $[8.08790, 8.09356]$ & 8.08810 & $1.44\mathrm{E}{-}03$ & $[8.08527, 8.09092]$ \\
94 & 6.23085 & 6.23213 & $1.37\mathrm{E}{-}03$ & $[6.22943, 6.23482]$ & 6.22929 & $1.37\mathrm{E}{-}03$ & $[6.22660, 6.23198]$ \\
96 & 4.52561 & 4.52705 & $1.26\mathrm{E}{-}03$ & $[4.52458, 4.52951]$ & 4.52389 & $1.26\mathrm{E}{-}03$ & $[4.52143, 4.52636]$ \\
98 & 3.05938 & 3.06084 & $1.09\mathrm{E}{-}03$ & $[3.05870, 3.06299]$ & 3.05762 & $1.09\mathrm{E}{-}03$ & $[3.05548, 3.05977]$ \\
100 & 1.90294 & 1.90409 & $8.94\mathrm{E}{-}04$ & $[1.90233, 1.90584]$ & 1.90169 & $8.94\mathrm{E}{-}04$ & $[1.89994, 1.90344]$ \\
102 & 1.08027 & 1.08100 & $6.83\mathrm{E}{-}04$ & $[1.07966, 1.08234]$ & 1.07945 & $6.83\mathrm{E}{-}04$ & $[1.07811, 1.08079]$ \\
104 & 0.55769 & 0.55800 & $4.89\mathrm{E}{-}04$ & $[0.55704, 0.55896]$ & 0.55708 & $4.89\mathrm{E}{-}04$ & $[0.55612, 0.55803]$ \\
106 & 0.26209 & 0.26223 & $3.30\mathrm{E}{-}04$ & $[0.26159, 0.26288]$ & 0.26164 & $3.29\mathrm{E}{-}04$ & $[0.26100, 0.26229]$ \\
108 & 0.11269 & 0.11275 & $2.12\mathrm{E}{-}04$ & $[0.11234, 0.11317]$ & 0.11232 & $2.11\mathrm{E}{-}04$ & $[0.11191, 0.11273]$ \\
110 & 0.04468 & 0.04469 & $1.30\mathrm{E}{-}04$ & $[0.04443, 0.04494]$ & 0.04444 & $1.30\mathrm{E}{-}04$ & $[0.04419, 0.04469]$ \\
\bottomrule
\end{tabular*}
\par\smallskip
\begin{minipage}{\textwidth}
\footnotesize
\noindent\emph{Notes.} Both simulation methods use $10,240,000$ sample paths. We can see that the FDM benchmarks lie in the narrow CIs of both exact simulation methods.
\end{minipage}
\end{table}

\subsection{Testing the Accuracy when \texorpdfstring{$\rho\neq 0$}{rho is nonzero}}

When $\beta<1$ and $\rho\neq 0$, the method of \citet{cai2017} relies on the approximate conditional distribution of $F_t$ derived by \citet{islah2009}, and hence they refer to the resulting method as semi-exact.
As noted by \citet{cai2017}, Islah's approximate conditional distribution of $F_t$ becomes less accurate as $T$ increases.
For $T>1$, they therefore further propose a piecewise semi-exact (PSE) simulation method based on time discretization (the discretization step size $\Delta$ is typically set to 1 or 0.5 to achieve satisfactory accuracy).
More recently, \citet{choi2026} derived a new approximate conditional distribution of $F_t$ that addresses the failure of Islah's approximate distribution to satisfy the martingale condition.
However, their simulation method is still not exact and also requires time discretization.
By contrast, our simulation method adopts a novel simulation framework and is exact under general parameter settings.
Therefore, the proposed simulation does not require any additional time discretization regardless of how large $T$ is.
To see this, we consider the same parameter setting as in Figure~4 of \citet{cai2017}: $F_0=K=1.10$, $\alpha_0=0.30$, $\beta=0.40$, $\nu=0.50$, and $\rho=-0.80$, and vary $T$ from 1 to 10.
The sample size is $1,000,000$. 

\begin{table}[H]
\centering
\caption{Testing the Accuracy of the Proposed Simulation Method When the Simulation Method of \citet{cai2017} is Semi-Exact ($\rho\neq 0$)}
\label{tab:maturity-prices}
\footnotesize
\setlength{\tabcolsep}{2pt}
\renewcommand{\arraystretch}{1.2}
\begin{tabular*}{\textwidth}{@{\extracolsep{\fill}}ccccccccccc@{}}
\toprule
 & & \multicolumn{3}{c}{Our method} &
 \multicolumn{3}{c}{Method of Cai et al.\ ($\Delta=1$)} &
 \multicolumn{3}{c}{Method of Choi et al.\ ($\Delta=1$)}\\
\cmidrule(lr){3-5}\cmidrule(lr){6-8}\cmidrule(l){9-11}
\addlinespace[2pt] 
$T$ & FDM &
 Price & Std.\ err. & $\dfrac{\text{Abs.\ err.}}{\text{Std.\ err.}}$ &
 Price & Std.\ err. & $\dfrac{\text{Abs.\ err.}}{\text{Std.\ err.}}$ &
 Price & Std.\ err. & $\dfrac{\text{Abs.\ err.}}{\text{Std.\ err.}}$\\[4pt]
\midrule
1 & 0.12261 & 0.12260 & $1.56\mathrm{E}{-}04$ & 0.09 & 0.12301 & $1.57\mathrm{E}{-}04$ & 2.53 & 0.12083 & $1.58\mathrm{E}{-}04$ & 11.25 \\
2 & 0.17045 & 0.17042 & $2.10\mathrm{E}{-}04$ & 0.13 & 0.17154 & $2.13\mathrm{E}{-}04$ & 5.11 & 0.16873 & $2.13\mathrm{E}{-}04$ & 8.07 \\
3 & 0.20430 & 0.20426 & $2.50\mathrm{E}{-}04$ & 0.16 & 0.20696 & $2.67\mathrm{E}{-}04$ & 9.94 & 0.20284 & $2.54\mathrm{E}{-}04$ & 5.76 \\
4 & 0.23006 & 0.23001 & $2.81\mathrm{E}{-}04$ & 0.20 & 0.23445 & $3.27\mathrm{E}{-}04$ & 13.42 & 0.22866 & $2.87\mathrm{E}{-}04$ & 4.88 \\
5 & 0.25035 & 0.25028 & $3.07\mathrm{E}{-}04$ & 0.23 & 0.25703 & $4.03\mathrm{E}{-}04$ & 16.58 & 0.24837 & $3.13\mathrm{E}{-}04$ & 6.31 \\
6 & 0.26670 & 0.26662 & $3.29\mathrm{E}{-}04$ & 0.25 & 0.27528 & $4.44\mathrm{E}{-}04$ & 19.33 & 0.26438 & $3.34\mathrm{E}{-}04$ & 6.95 \\
7 & 0.28012 & 0.28003 & $3.47\mathrm{E}{-}04$ & 0.26 & 0.29053 & $4.90\mathrm{E}{-}04$ & 21.25 & 0.27740 & $3.54\mathrm{E}{-}04$ & 7.70 \\
8 & 0.29131 & 0.29121 & $3.63\mathrm{E}{-}04$ & 0.27 & 0.30327 & $5.28\mathrm{E}{-}04$ & 22.68 & 0.28875 & $5.37\mathrm{E}{-}04$ & 4.76 \\
9 & 0.30075 & 0.30065 & $3.77\mathrm{E}{-}04$ & 0.27 & 0.31444 & $5.75\mathrm{E}{-}04$ & 23.83 & 0.29787 & $3.82\mathrm{E}{-}04$ & 7.53 \\
10 & 0.30881 & 0.30870 & $3.90\mathrm{E}{-}04$ & 0.27 & 0.32361 & $6.37\mathrm{E}{-}04$ & 23.25 & 0.30571 & $3.99\mathrm{E}{-}04$ & 7.78 \\ 
\addlinespace[2pt]
\bottomrule
\end{tabular*}
\par\smallskip
\begin{minipage}{\textwidth}
\footnotesize
\noindent\emph{Notes.} The sample size is $1,000,000$. The proposed exact simulation method requires no additional time discretization and therefore we take $\Delta=T$.
\end{minipage}
\end{table}

\begin{figure}[htbp]
\centering
\caption{Comparing the Accuracy of the Proposed Simulation Method When the Simulation Method of \citet{cai2017} is Semi-Exact ($\rho\neq 0$)}
\label{fig:maturity-prices} 
\includegraphics[width=0.95\linewidth]{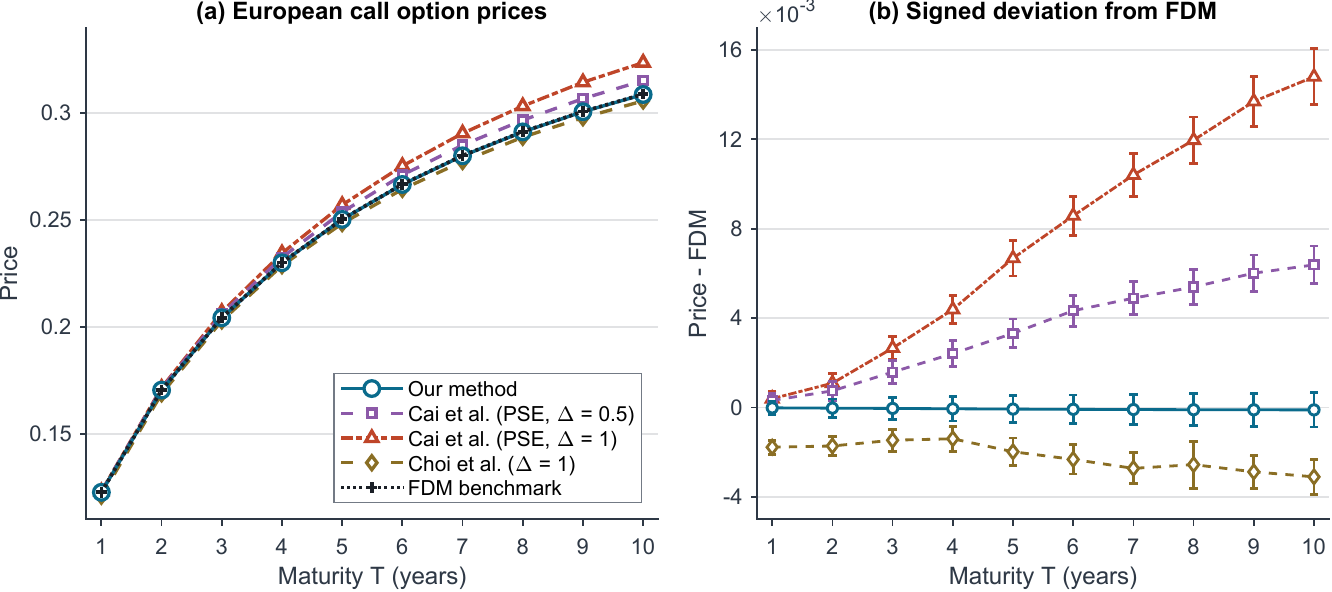}
\par\smallskip
\begin{minipage}{\textwidth}
\footnotesize
\noindent\emph{Notes.} Panel (a) shows prices for maturities from one to ten years. Panel (b) shows signed deviations from the same FDM benchmark at each maturity. Error bars show pointwise 95\% Monte Carlo confidence intervals (plus or minus 1.96 standard errors).
\end{minipage}
\end{figure}

Table~\ref{tab:maturity-prices} presents the numerical results of the proposed exact simulation method, the PSE method of \citet{cai2017}, the method of \citet{choi2026}, and the FDM.
Figure~\ref{fig:maturity-prices} illustrates how the pricing errors accumulate as $T$ rises. 
As one can see from the left panel of Figure~\ref{fig:maturity-prices}, both the method of \citet{cai2017} and that of \citet{choi2026} exhibit increasingly evident deviations from the FDM benchmarks as $T$ increases.
Although the deviations could be reduced by decreasing the discretization step size $\Delta$, this requires more computational efforts and the resulting bias remains difficult to analyze. 
In contrast, the proposed exact simulation method requires no further time discretization (with $\Delta=T$) and in theory yields unbiased estimates of the European call option prices.
We can see that our price estimates closely align with the FDM benchmarks.
The error bars in the right panel of Figure~\ref{fig:maturity-prices} also indicate that the deviations of the proposed estimates from the FDM benchmarks are not statistically different from zero.

\section{Conclusion}\label{sec:conclusion} 

Exact simulation under the SABR model has remained an open problem for more than 20 years since its introduction by \cite{hagan2002}, and in this paper we provide a ``complete solution'' to this problem.
By deriving an exact formula for the Fourier--Laplace transform and applying numerical transform inversion, we obtain the exact distribution under the general parameter setting of the SABR model.
Our method covers both types of boundary conditions considered in the literature.
While we use ``exact simulation'' in the same sense as \cite{broadieKaya2006} and \cite{cai2017}, we also quantify different sources of error that are typically treated as negligible, and theoretically show that their combined effect can be made arbitrarily small.
Our numerical experiments verify that our method outperforms all competing methods when exact simulation of the SABR model has previously been unavailable, i.e., when $\beta\neq 1$ and $\rho\neq 0$.
Despite adopting a completely different simulation framework from that of \cite{cai2017}, our method achieves almost the same standard errors for option price estimates, without sacrificing statistical efficiency.

\bibliographystyle{elsarticle-harv}
\bibliography{references}

\appendix
\section{Absorbing and reflecting boundary conditions at zero}\label{app:boundary-conditions}

Let $t(u)$ be the inverse of $u(t)=\int_0^t\alpha_l^2\,dl$, and write $\widehat F_u=F_{t(u)}$ and $\widehat\alpha_u=\alpha_{t(u)}$.
In variance time, the Brownian motions $B^F$ and $B^\alpha$ driving the price and volatility satisfy $d\langle B^F,B^\alpha\rangle_u=\rho\,du$.
The price satisfies $d\widehat F_u=\widehat F_u^\beta\,dB^F_u$ while it is positive, and $\widehat\alpha_u=\alpha_0+\nu B^\alpha_u$ up to the first zero of $\widehat\alpha$.
Thus $\widehat F$ is in natural scale with speed density $2x^{-2\beta}$ for $x>0$.
The boundary test for accessibility is $\int_0^1 x^{1-2\beta}\,dx<\infty$, which holds exactly when $\beta<1$.
Among these cases, zero is regular exactly when $\int_0^1 x^{-2\beta}\,dx<\infty$, or $0\le\beta<1/2$.
For $1/2\le\beta<1$, zero is an exit boundary.

Under the absorbing boundary condition, $\widehat F$ stays at zero after its first visit, and $\widehat\alpha$ continues with the same Brownian motion $B^\alpha$.
Under the reflecting boundary condition ($0\le\beta<1/2$), the speed measure has no atom at zero, so $\widehat F$ spends zero time there.
Set $Z_u=\widehat F_u^{\,2(1-\beta)}/(1-\beta)^2$.
The function $x\mapsto x^{2(1-\beta)}$ has derivative zero at the origin and a locally integrable second derivative, so the boundary regulator contributes zero in It\^o's formula.
The resulting squared Bessel equation is
\begin{align*}
  dZ_u&=2\sqrt{Z_u}\,dB^F_u+\frac{1-2\beta}{1-\beta}\,du,
  \qquad Z_0=\frac{F_0^{\,2(1-\beta)}}{(1-\beta)^2}.
\end{align*}
Since this equation has a pathwise unique nonnegative solution, the Brownian motion $B^F$ determines the reflected price through every visit to zero.

Under either boundary condition, the construction from the two Brownian motions gives a strong Markov pair $(\widehat F,\widehat\alpha)$ up to the first zero of $\widehat\alpha$.
The inverse clock is $t(u)=\int_0^u\widehat\alpha_l^{-2}\,dl$.
This integral diverges at the first zero of $\widehat\alpha$, since otherwise both the drift integral and the Brownian integral in It\^o's formula for $\log\widehat\alpha_u$ would have finite limits there.
The inverse clock therefore covers every finite maturity and preserves the strong Markov property.
The invertible transformations in~\eqref{eq:sabr-time-scale} and~\eqref{eq:sabr-variables} give the same property for $(R,V)$ when $0\le\beta<1$.

\section{Proofs for Section~\ref*{sec:exact-simulation}}\label{app:simulation-proofs}
\subsection{Proof of Proposition~\ref*{prop:tilt}}\label{app:conditional-tilt}

Fix $a\in\mathbb R$ and $b\ge0$.
For every Borel set $A\subseteq\mathbb R$, the change of measure in~\eqref{eq:vol-tilt} at $s=\tau$ gives
\begin{align*}
  \int_A h_a(b,v)\,dv
  &=\mathbb E_{\mathbb P}\!\left[e^{aV_\tau-a(a-1)\tau/2}
  \mathbf1_{\{R_\tau>b,\,V_\tau\in A\}}\right]\\
  &=\int_A e^{av-a(a-1)\tau/2}h_0(b,v)\,dv .
\end{align*}
Thus $h_a(b,v)=e^{av-a(a-1)\tau/2}h_0(b,v)$ for almost every $v$.
Both sides are continuous in $v$ by \ref{app:backward-fourier}, so the equality holds for every $v$.
By~\eqref{eq:tilted-normal}, the same factor multiplies $g_{0,\tau}(v)$ to give $g_{a,\tau}(v)>0$.
It cancels in $h_a(b,v)/g_{a,\tau}(v)$, and~\eqref{eq:untilted-ratio} gives~\eqref{eq:tilted-ratio}.

\subsubsection{The backward equation and transform inversion}\label{app:backward-fourier}

Under the change of measure in~\eqref{eq:vol-tilt}, $B^{(1)}_s$ and $B^{(2)}_s-as$ are independent standard Brownian motions.
Write $D(r)=1-2\rho r+r^2$.
By~\eqref{eq:sabr-ratio-sde}--\eqref{eq:sabr-log-vol-sde}, the generator of $(R,V)$ at $(r,x)$ for $r>0$ is
\begin{align*}
  &\frac{D(r)}{2}\partial_{rr}+(\rho-r)\partial_{rx}+\frac12\partial_{xx}
  +\left[(1-a)(r-\rho)-\frac{\beta}{2(1-\beta)r}\right]\partial_r
  +\left(a-\tfrac12\right)\partial_x .
\end{align*}
Starting $V$ at $x$ shifts $V_s$ by $x$ and leaves $R$ unchanged, so the expectation in~\eqref{eq:chi} becomes $e^{i\xi x}\chi_a(s,b,\xi;r)$.
In the backward Kolmogorov equation for this expectation, division by $e^{i\xi x}$ gives $i\xi(\rho-r)\partial_r\chi_a$ from the mixed derivative and $\delta_a(\xi)\chi_a$ from the derivatives in $x$ alone.
This gives~\eqref{eq:chi-pde}, which holds classically for $s>0$ and $r>0$ by interior parabolic regularity since the covariance matrix has determinant $D(r)-(\rho-r)^2=1-\rho^2>0$.

For $r\ne b$, path continuity gives $\chi_a(s,b,\xi;r)\to\mathbf1_{\{r>b\}}$ as $s\downarrow0$.
Since $|\chi_a|\le1$, dominated convergence gives the same initial condition in the sense of distributions on $r>0$.
For $\operatorname{Re}\Lambda>0$, integration by parts in $s$ gives $\Lambda\mathcal U_a-\mathbf1_{\{r>b\}}$ as the Laplace transform of $\partial_s\chi_a$ in this sense.
It follows that~\eqref{eq:tail-ode} holds in the sense of distributions on $r>0$ and classically away from $b$.
For $b>0$, continuity of $\mathcal U_a$ at $b$ follows by dominated convergence in~\eqref{eq:laplace-chi}.
Since $D(b)>0$, a jump in $\mathcal U_a'$ at $b$ would give a point mass on the left of~\eqref{eq:tail-ode}, while the right-hand side is a bounded function.
The first derivatives therefore agree at $b$ as well.

Fix $r>0$ and $s>0$, and let $\sigma$ be the earlier of $s$ and the first exit of $R$ from $(r/2,2r)$.
Under $\mathbb Q^a_r$, an orthogonal rotation gives independent Brownian motions $B^R$ and $B^\perp$ such that, up to $\sigma$, $B^R$ drives $R$ with coefficient $\sqrt{D(R_u)}$ and
\begin{align*}
  dV_u&=(a-\tfrac12)\,du
  +\frac{\rho-R_u}{\sqrt{D(R_u)}}\,dB^R_u
  +\frac{\sqrt{1-\rho^2}}{\sqrt{D(R_u)}}\,dB^\perp_u .
\end{align*}
Since the coefficients of $R$ are smooth on this interval, its stopped path and $\sigma$ are determined by $B^R$.
Given $B^R$ up to $\sigma$, the integral with respect to $B^\perp$ is centered Gaussian, so the conditional variance of $V_\sigma$ is
\begin{align*}
  A_\sigma&=(1-\rho^2)\int_0^\sigma \frac{du}{D(R_u)}.
\end{align*}
By the strong Markov property and translation in $V$, the conditional law of $(R_s,V_s-V_\sigma)$ given the past at $\sigma$ depends only on $(R_\sigma,\sigma)$.
Both are determined by the stopped driver $B^R$, so conditioning also on $(R_s,V_s-V_\sigma)$ leaves the conditional law of $V_\sigma$ unchanged.
Under this conditioning, $R_s$ is known and $V_s$ has a Gaussian density $K_a(v)$ with variance $A_\sigma$.

On $(r/2,2r)$ the drift and variance rate of $R$ are bounded, and $A_\sigma\ge c\sigma$ for some $c>0$.
For all sufficiently small $0<u<s$, an exit by $u$ requires a displacement of at least $r/2$, of which the drift can account for at most $r/4$.
The quadratic variation of the stopped martingale up to $u$ is at most $u\max_{r/2\le y\le 2r}D(y)$, so the exponential maximal inequality gives $\mathbb Q^a_r(\sigma\le u)\le2e^{-c'/u}$ for some $c'>0$.
This implies $\mathbb E^a_r[A_\sigma^{-1/2}]<\infty$.

For any Borel set $A\subseteq[0,\infty)$, conditioning as above gives
\begin{align*}
  \mathbb Q^a_r(R_s\in A,\,V_s\in dv)
  &=\mathbb E^a_r[\mathbf1_{\{R_s\in A\}}K_a(v)]\,dv .
\end{align*}
Since $K_a(v)\le(2\pi A_\sigma)^{-1/2}$, the expectation is continuous in $v$ by dominated convergence.
Taking $A=(b,\infty)$ gives a continuous version of $h_a(s,b,v;r)$, and taking $A=[0,\infty)$ gives the normal density $g_{a,s}(v)>0$ at every $v$ by continuity.
Dividing the expectation by $g_{a,s}(v)$ thus gives a conditional law of $R_s$ given $V_s=v$ for every $v$.
The Fourier transform of $K_a$ has modulus $e^{-\xi^2 A_\sigma/2}$, so~\eqref{eq:chi} gives
\begin{align*}
  \int_{\mathbb R}|\chi_a(s,b,\xi;r)|\,d\xi
  &\le \int_{\mathbb R}\mathbb E^a_r[e^{-\xi^2 A_\sigma/2}]\,d\xi
  =\sqrt{2\pi}\,\mathbb E^a_r[A_\sigma^{-1/2}]<\infty .
\end{align*}
Fourier inversion therefore recovers $h_a(s,b,v;r)$ at every $v$.
At $s=\tau$ and $r=R_0$, conjugate symmetry gives~\eqref{eq:invert-fourier-tail}.

\subsection{Proof of Proposition~\ref*{prop:endpoint-series}}

To find the leading powers at zero and at infinity, substitute $r^w$ into the left-hand side of the homogeneous form of~\eqref{eq:tail-ode} and multiply by $-2$.
The resulting expression is
\begin{align*}
  &w\left(w-\frac{1}{1-\beta}\right)r^{w-2}-2\rho w(w-a-i\xi)r^{w-1}
  +(w-m_-)(w-m_+)r^w .
\end{align*}
Here $m_-$ and $m_+$ are the roots of $w^2+(1-2a-2i\xi)w-2(\Lambda-\delta_a(\xi))$.

At zero, the coefficient of $r^{w-2}$ must vanish, so the possible exponents are $0$ and $1/(1-\beta)$.
Take $A_0=1$ in~\eqref{eq:endpoint-series}.
Under the absorbing boundary condition, the exponent $\theta=1/(1-\beta)$ gives $u_0(0)=0$.
The reflecting boundary condition requires a zero derivative with respect to scale at zero.
The scale density of $R$ is asymptotic to a positive constant times $r^{\beta/(1-\beta)}$, whereas the solution with $\theta=1/(1-\beta)$ has $r^{-\beta/(1-\beta)}u_0'(r)\to1/(1-\beta)$.
We therefore take $\theta=0$ under the reflecting boundary condition.
The coefficient of $r^{\theta-1}$ in the series equation gives
\begin{align*}
  (\theta+1)\left(\theta+1-\frac{1}{1-\beta}\right)A_1
  &=2\rho\theta(\theta-a-i\xi).
\end{align*}
This gives $A_1=2\rho\theta(\theta-a-i\xi)/(1+\theta)$ under the absorbing boundary condition and $A_1=0$ under the reflecting boundary condition for $0<\beta<1/2$.
At $\beta=0$ and $\theta=0$, both sides vanish, and the reflecting boundary condition $u_0'(0)=0$ fixes $A_1=0$.
Thus the reflecting solution has $u_0'(r)=O(r)$, and its weighted derivative tends to zero because $\beta/(1-\beta)<1$.

At infinity, the coefficient of $r^w$ must vanish, so the possible exponents are $m_-$ and $m_+$.
Since $\operatorname{Re}\Lambda>0$, the real part of $\sqrt{(a-1/2)^2+2\Lambda}$ exceeds $|a-1/2|$, which gives $\operatorname{Re}m_-<0<\operatorname{Re}m_+$.
We therefore take the solution with leading term $r^{m_-}$ and normalize it by $C_0=1$.
The coefficient of $r^{m_--1}$ gives $(1+m_+-m_-)C_1=2\rho m_-(m_--a-i\xi)$.
Since $m_-+m_+=2(a+i\xi)-1$, this simplifies to $C_1=-\rho m_-$.

For $j\ge2$, collecting the coefficients of $r^{\theta+j-2}$ at zero and $r^{m_--j}$ at infinity gives the two recurrences in~\eqref{eq:endpoint-recurrences}.
The factor multiplying $A_j$ is $j(\theta+j)>0$ under the absorbing boundary condition and $j(j-1/(1-\beta))>0$ under the reflecting boundary condition.
The factor multiplying $C_j$ is nonzero because $\operatorname{Re}(m_+-m_-)>0$.
Each recurrence therefore determines its coefficients from the first two.

At zero the ODE has a regular singular point for $\beta>0$ and an ordinary point for $\beta=0$.
The change of variable $t=1/r$ maps infinity to a regular singular point at $t=0$.
The roots $\rho\pm i\sqrt{1-\rho^2}$ of $D$ and their reciprocals all have modulus one.
After the leading powers are factored out, the series in $r$ and $1/r$ therefore converge absolutely for $0<r<1$ and $r>1$, respectively.
To continue either solution along the positive real axis, solve the ODE for $u''$ at a center $x>0$ and differentiate to obtain the Taylor coefficients from $u(x)$ and $u'(x)$.
The distances from $x$ to zero and to either root of $D$ are $x$ and $\sqrt{D(x)}$, respectively.
Thus a Taylor step of length at most $\min\{x,\sqrt{D(x)}\}/2$ lies inside the disk of analyticity, and finitely many such steps suffice on any compact subinterval of $(0,\infty)$.

\subsubsection{Verification of the matching formulas}\label{app:ode-matching}
Let $f$ be a bounded solution of~\eqref{eq:tail-ode} with right-hand side $q(r)=\mathbf1_{\{r>b\}}$ or $q(r)=0$, satisfying the prescribed boundary condition at zero.
For $b>0$, require $f$ and $f'$ to be continuous at $b$.
Fix $t>0$ and let $\sigma$ be $t$ under the reflecting boundary condition and the earlier of $t$ and the first visit to zero under the absorbing boundary condition.
Applying It\^o's formula to $e^{-\Lambda s+i\xi V_s}f(R_s)$ up to $\sigma$ gives
\begin{align*}
  f(r)&=\mathbb E^a_r\!\left[
  e^{-\Lambda\sigma+i\xi V_\sigma}f(R_\sigma)
  +\int_0^\sigma e^{-\Lambda s+i\xi V_s}q(R_s)\,ds\right].
\end{align*}
In the interior the drift of the product is $-e^{-\Lambda s+i\xi V_s}q(R_s)$ by~\eqref{eq:tail-ode}, and continuity of $f'$ removes the local time term at $b>0$.

To justify the identity at zero under the reflecting boundary condition, write $Y=R^2$.
At $Y=r^2$, its drift is $D(r)+2(1-a)r(r-\rho)-\beta/(1-\beta)$, its variance rate is $4r^2D(r)$, and its covariation rate with $V$ is $2r(\rho-r)$.
The boundary regulator contributes zero to $Y$ because $x^{2(1-\beta)}$ has derivative zero at $x=0$.
Near zero, $f$ is a multiple of the reflecting solution $u_0$ plus a constant, since $q$ is constant there.
The series for $u_0$ in~\eqref{eq:endpoint-series} has no linear term, so $G(y)=f(\sqrt y)$ has bounded first derivative and $G''(y)=O(y^{-1/2})$ as $y\downarrow0$.
Apply It\^o's formula with $G(Y_s+\varepsilon)$ and let $\varepsilon\downarrow0$ after localization.
The variance rate is $O(y)$, so the term involving $G''(y+\varepsilon)$ is $O(\sqrt y)$ uniformly in $\varepsilon$ near zero, and $Y$ spends zero time there.
Boundedness of $f$ and $q$ then allows removal of the localization in the expectation.

The terminal term in the expectation has modulus at most $e^{-t\operatorname{Re}\Lambda}\|f\|_\infty$, since $f(0)=0$ if the process is absorbed before $t$.
Also, $q(R_s)=0$ after absorption.
Letting $t\to\infty$ gives $f=0$ when $q=0$ and gives the transform in Definition~\ref{def:fl-tail} when $q(r)=\mathbf1_{\{r>b\}}$.
If $W(b)=0$ for some $b>0$, uniqueness of the homogeneous ODE for given value and derivative at $b$ would make $u_0$ and $u_\infty$ proportional.
This would give a nonzero bounded homogeneous solution satisfying the boundary condition at zero, which we have just ruled out.
Thus $W(b)\ne0$, and the two matching conditions determine the coefficients in~\eqref{eq:tail-matched}.

For $b=0$ under the absorbing boundary condition, it remains to verify that the denominator $u_\infty(0)$ in~\eqref{eq:tail-at-zero} is finite and nonzero.
Here $\theta=1/(1-\beta)$, and the coefficient of $u'$ in the homogeneous ODE after division by the coefficient of $u''$ is $(1-\theta)/r+O(1)$ near zero.
Abel's identity therefore gives $W(r)\sim c r^{\theta-1}$ with $c\ne0$.
Since $u_0(r)\sim r^\theta$, we have $(u_\infty/u_0)'=W/u_0^2\sim c r^{-\theta-1}$.
Integration gives $u_\infty(r)/u_0(r)\sim-(c/\theta)r^{-\theta}$, so $u_\infty(0)=-c/\theta\ne0$.
The condition $f(0)=0$ now gives the first line of~\eqref{eq:tail-at-zero}.
Under the reflecting boundary condition, the constant $1/(\Lambda-\delta_a(\xi))$ already satisfies the boundary condition, giving the second line.

Under the reflecting boundary condition, the speed measure of $R$ has no atom at zero, and the law of $R_\tau$ has a density with respect to this measure \citep[Section~2]{salminen2021}.
Hence $g_{0,\tau}(v)-h_0(0,v)$ integrates to $\mathbb P(R_\tau=0)=0$.
This difference is continuous and nonnegative by \ref{app:backward-fourier}, so it vanishes for every $v$, and~\eqref{eq:untilted-ratio} gives $H_v(0)=0$.

\subsection{Proof of Corollary~\ref*{cor:endpoint-truncation}}\label{app:endpoint-truncation}

\noindent\textit{The constants $M_0(q)$ and $M_\infty(q)$.}
Fix $0<q<1$.
We first bound $q^j|A_j|$ and $q^j|C_j|$ for all $j$ using finitely many coefficients from each series.
Write either recurrence in~\eqref{eq:endpoint-recurrences} as $L(j)c_j=P(j)c_{j-1}+Q(j)c_{j-2}$, where $c_j=A_j$ or $c_j=C_j$ and $L$ is the monic quadratic on the left.
The coefficients of $j^2$ in $P(j)$ and $Q(j)$ are $2\rho$ and $-1$, so $P(j)/L(j)\to 2\rho$ and $Q(j)/L(j)\to-1$.
The limiting recurrence sends $(v,w)$ to $(2\rho v-w,v)$ and preserves the norm
\begin{align*}
  N(v,w)&=\bigl(|v|^2+|w|^2-2\rho\operatorname{Re}(v\bar w)\bigr)^{1/2}.
\end{align*}
Put $h=\sqrt{1-\rho^2}$.
Completing the square gives $h\max\{|v|,|w|\}\le N(v,w)\le |v|+|w|$.
Thus, with $N_j=N(c_j,c_{j-1})$, the triangle inequality gives $N_j\le g_jN_{j-1}$, where
\begin{align*}
  g_j&=1+\frac{|P(j)/L(j)-2\rho|+|Q(j)/L(j)+1|}{h},
  \qquad j\ge2.
\end{align*}

We choose $J$ so that $qg_j\le1$ for every $j\ge J$.
Write $P(j)-2\rho L(j)=s_1j+s_0$ and $Q(j)+L(j)=t_1j+t_0$.
For $j\ge3$, both recurrences satisfy $|L(j)|\ge j^2/3$.
For $A_j$, $L(j)\ge j^2$ under the absorbing boundary condition and $L(j)\ge j(j-2)\ge j^2/3$ under the reflecting boundary condition.
For $C_j$, $|L(j)|=j|j+m_+-m_-|\ge j^2$ since $\operatorname{Re}(m_+-m_-)>0$.
It therefore suffices to take the smallest integer $J\ge3$ satisfying
\begin{equation}\label{eq:endpoint-majorant-index}
  \frac{3}{h}\left(\frac{|s_1|+|t_1|}{J}
  +\frac{|s_0|+|t_0|}{J^2}\right)\le\frac{1-q}{q}.
\end{equation}
The left-hand side is nonincreasing in $J$ and tends to zero, so such a $J$ exists and the inequality holds at every subsequent index.
Consequently $q^jN_j\le q^{J-1}N_{J-1}$ for $j\ge J$, and
\begin{align*}
  q^j|c_j|&\le \frac{q^{J-1}}{h}\bigl(|c_{J-1}|+|c_{J-2}|\bigr),
  \qquad j\ge J.
\end{align*}
Let $J_0$ and $J_\infty$ be the indices obtained from~\eqref{eq:endpoint-majorant-index} for $A_j$ and $C_j$, respectively.
For each series, take the larger of the bound for $j\ge J$ and the largest computed value of $q^j|c_j|$ for $j<J$.
This gives the constants in Corollary~\ref{cor:endpoint-truncation},
\begin{equation}\label{eq:endpoint-majorant}
  \begin{aligned}
    M_0(q)&=\max\left\{\max_{0\le j<J_0}q^j|A_j|,\,
    \frac{q^{J_0-1}}{h}\bigl(|A_{J_0-1}|+|A_{J_0-2}|\bigr)\right\},\\
    M_\infty(q)&=\max\left\{\max_{0\le j<J_\infty}q^j|C_j|,\,
    \frac{q^{J_\infty-1}}{h}\bigl(|C_{J_\infty-1}|+|C_{J_\infty-2}|\bigr)\right\}.
  \end{aligned}
\end{equation}

\noindent\textit{Truncation of the endpoint series.}
For $0<r<q$, the bound $|A_j|\le M_0(q)q^{-j}$ gives $|A_jr^j|\le M_0(q)(r/q)^j$.
For $1/r<q$, the bound $|C_j|\le M_\infty(q)q^{-j}$ gives $|C_jr^{-j}|\le M_\infty(q)(1/(rq))^j$.
Summing each geometric series from $j=n$ and multiplying by $r^\theta$ and $r^{\operatorname{Re}m_-}$, respectively, proves~\eqref{eq:endpoint-truncation}.

The matching formula~\eqref{eq:tail-matched} also requires the first derivatives.
Write $u_n(r)=\sum_{j=0}^{n-1}c_jr^{p+\sigma j}$, with $(p,\sigma,c_j)=(\theta,1,A_j)$ for $u_0$ and $(m_-,-1,C_j)$ for $u_\infty$.
Let $M(q)$ denote the corresponding constant in~\eqref{eq:endpoint-majorant} and put $t=r^\sigma/q<1$.
Differentiating term by term and using $|p+\sigma(n+k)|\le |p+\sigma n|+k$ gives
\begin{equation}\label{eq:endpoint-derivative-error}
  |u'(r)-u_n'(r)|\le r^{\operatorname{Re}p-1}M(q)t^n
  \left(\frac{|p+\sigma n|}{1-t}+\frac{t}{(1-t)^2}\right).
\end{equation}

If $n\ge2$, both~\eqref{eq:endpoint-truncation} and~\eqref{eq:endpoint-derivative-error} can also be evaluated using the last two retained coefficients.
Iterating $N_j\le g_jN_{j-1}$ from $n-1$ gives $q^j|c_j|\le M_n(q)$ for $j\ge n$, where
\begin{align*}
  M_n(q)&=\frac{q^{n-1}N(c_{n-1},c_{n-2})}{h}
  \prod_{k=n}^{J-1}\max\{1,qg_k\}.
\end{align*}
Here $J$ is $J_0$ or $J_\infty$ for the corresponding series, and the product equals one when $n\ge J$.

\noindent\textit{Error in Taylor continuation.}
To evaluate a solution outside its endpoint series interval, we continue its value and first derivative together.
At a real center $y>0$ write $Y=(u,u')^\mathsf{T}$ and choose a disk radius $0<H<\min\{y,\sqrt{D(y)}\}$.
On $|z-y|\le H$, $Y$ satisfies the first-order system obtained from the homogeneous form of~\eqref{eq:tail-ode}.
Its matrix has infinity norm at most
\begin{align*}
  K&=\max\left\{1,\,
  \frac{2|\Lambda-\delta_a(\xi)|+2|1-a-i\xi|(|y-\rho|+H)
  +\beta/[(1-\beta)(y-H)]}
  {(\sqrt{D(y)}-H)^2}\right\}.
\end{align*}
Indeed, each root of $D$ is at distance $\sqrt{D(y)}$ from $y$, so $|D(z)|\ge(\sqrt{D(y)}-H)^2$, while $|z|\ge y-H$.
Suppose the starting vector $\widehat Y$ has error at most $E$ in the infinity norm.
For a step $\ell$ with $|\ell|<H$, let $t=|\ell|/H$ and compute the first $n$ Taylor terms of the vector solution starting at $\widehat Y$.
In exact arithmetic the distance from this polynomial at $y+\ell$ to the true vector $Y(y+\ell)$, in the infinity norm, is at most
\begin{equation}\label{eq:ordinary-taylor-error}
  e^{K|\ell|}E+\|\widehat Y\|_\infty e^{KH}\frac{t^n}{1-t}.
\end{equation}
The first term follows by applying Gronwall's inequality along the step to the difference of the two solutions.
On the whole disk the solution starting at $\widehat Y$ is bounded by $\|\widehat Y\|_\infty e^{KH}$, by the same argument along each radius.
Cauchy's coefficient estimate and the sum of the omitted powers give the second term.
At the first center, take $E$ to be the larger of the bounds for the value in~\eqref{eq:endpoint-truncation} and the first derivative in~\eqref{eq:endpoint-derivative-error}.
At each subsequent center, use the bound from the preceding step in~\eqref{eq:ordinary-taylor-error} as the new $E$.

\section{Proofs for Section~\ref*{sec:error-analysis}}\label{app:error-proofs}
\subsection{Proof of Proposition~\ref*{prop:conditional-cdf-error}}
\subsubsection{Fourier discretization and truncation}\label{app:error-fourier}

We first evaluate the trapezoidal rule in~\eqref{eq:numerical-conditional-cdf} using the exact values of $\chi_a$.
The spacing $\Delta_\xi$ determines the error of the infinite trapezoidal sum, and the cutoff $K$ determines the additional error from truncating that sum.

\noindent\textit{Fourier spacing.}
Put $P=2\pi/\Delta_\xi$.
The sum of the translates $h_a(b,v+\ell P)$ over $\ell\in\mathbb Z$ is a continuous $P$-periodic function of $v$, since $h_a$ is continuous in $v$ and $0\le h_a(b,v)\le g_{a,\tau}(v)$ gives locally uniform convergence.
Integration over one period gives the Fourier coefficient $\chi_a(\tau,b,j\Delta_\xi;R_0)/P$ for the basis function $e^{-ij\Delta_\xi v}$.
The frequency bound proved below makes the Fourier series absolutely convergent, so
\begin{align*}
  \frac{\Delta_\xi}{2\pi}\sum_{j\in\mathbb Z}e^{-ij\Delta_\xi v}
  \chi_a(\tau,b,j\Delta_\xi;R_0)
  &=\sum_{\ell\in\mathbb Z}h_a(b,v+\ell P).
\end{align*}
By conjugate symmetry, the left-hand side is the infinite trapezoidal sum on the nonnegative frequencies, with half weight at zero.
On the right, the term $\ell=0$ is $h_a(b,v)$, so the spacing error is the sum over $\ell\ne0$.
Bound each translate by the normal density in~\eqref{eq:tilted-normal}, pair the terms at $v+\ell P$ and $v-\ell P$, and divide by $g_{a,\tau}(v)$ as in~\eqref{eq:tilted-ratio}.
With $\bar{M}=\max_{v\in\mathcal V}|v-(a-1/2)\tau|$, this gives
\begin{equation}\label{eq:error-spacing}
  \sup_{v\in\mathcal V}\sup_{b\ge0}
  \frac{\sum_{\ell\ne0}h_a(b,v+\ell P)}{g_{a,\tau}(v)}
  \le 2\sum_{\ell=1}^\infty e^{-(\ell P)^2/(2\tau)}
  \cosh(\ell P\bar{M}/\tau).
\end{equation}
For $\ell\ge j\ge1$, the ratio of successive summands on the right is at most $\exp\{[P\bar{M}-(j+1/2)P^2]/\tau\}$, so the remaining sum has a geometric bound once $(j+1/2)P>\bar{M}$.

\noindent\textit{Fourier cutoff.}
To bound the frequencies omitted from the sum, set $c=\sqrt{1-\rho^2}$, $s=R_0/2$, and $I=[R_0-s,R_0+s]$.
Let $T_I$ be the first exit time of $R$ from the interior of $I$ and put $\sigma=T_I\wedge\tau$.
The conditional Gaussian argument in \ref{app:backward-fourier} applied up to $\sigma$ gives, for every $b\ge0$ and $x=|\xi|$,
\begin{align*}
  |\chi_a(\tau,b,\xi;R_0)|
  &\le \mathbb E^a_{R_0}\!\left[e^{-x^2 A_\sigma/2}\right],
  \qquad A_\sigma=c^2\int_0^\sigma\frac{du}{D(R_u)} .
\end{align*}
The bound is uniform in $b$ because $\mathbf1_{\{R_\tau>b\}}\le1$ under the conditioning used there.
On $I$, the variance rate and the absolute drift of $R$ under $\mathbb Q^a$ are bounded by $D_*$ and $b_*$, respectively, where
\begin{align*}
  D_*&=\max_{r\in I}D(r),\qquad
  b_*=|1-a|\max_{r\in I}|r-\rho|
  +\frac{\beta}{2(1-\beta)(R_0-s)}.
\end{align*}
For $0<t\le\tau$ with $b_*t\le s/2$, exit by time $t$ requires the stopped martingale part of $R$ to move by at least $s/2$ in absolute value.
Its quadratic variation up to $t$ is at most $D_*t$, so the exponential maximal inequality gives $\mathbb Q^a_{R_0}(T_I\le t)\le 2e^{-s^2/(8D_*t)}$.
On $\{T_I>t\}$, we have $A_\sigma\ge c^2t/D_*$.
Splitting the expectation over these two events gives
\begin{align*}
  |\chi_a(\tau,b,\xi;R_0)|
  &\le 2e^{-s^2/(8D_*t)}+e^{-x^2c^2t/(2D_*)}.
\end{align*}
Taking $t=s/(2cx)$ makes the two exponents equal and meets both restrictions on $t$ whenever $x\ge H$, where
\begin{align*}
  H&=\max\left\{\frac{s}{2c\tau},\frac{b_*}{c}\right\},
  \qquad \kappa=\frac{cs}{4D_*}.
\end{align*}
It follows that $|\chi_a(\tau,b,\xi;R_0)|\le 3e^{-\kappa x}$ for $x\ge H$ under either boundary condition, since $I$ lies inside $(0,\infty)$.
Combining this with $|\chi_a|\le1$, take $u(x)=1$ for $0\le x<H$ and $u(x)=\min\{1,3e^{-\kappa x}\}$ for $x\ge H$.

Both trapezoidal sums assign weight $1/2$ at frequency zero.
At $K=(N_1-1)\Delta_\xi$, the finite sum retains half the weight of the infinite sum and discards all higher frequencies.
Since $g_*=\min_{v\in\mathcal V}g_{a,\tau}(v)=e^{-\bar{M}^2/(2\tau)}/\sqrt{2\pi\tau}$, the cutoff contribution to the conditional CDF error is bounded uniformly in $v\in\mathcal V$ and $b\ge0$ by
\begin{equation}\label{eq:error-cutoff}
  \frac{\Delta_\xi}{\pi g_*}
  \left[\frac12 u(K)+\sum_{\ell=1}^\infty u(K+\ell\Delta_\xi)\right].
\end{equation}
The summands are geometric once $K+\ell\Delta_\xi\ge\max\{H,\log(3)/\kappa\}$.

\subsubsection{Time regularity and Euler inversion}\label{app:error-euler}

Write $f(t)=\chi_a(t,b,\xi;R_0)$ for $b\ge0$ and $\xi\in\mathbb R$.
For $A>0$ and integers $n,m\ge1$, let $E_{n,m}f$ denote the value in~\eqref{eq:euler-chi} computed from the exact Laplace transform of $f$.
For each integer $p\ge2$, we construct below a constant $L_p$ such that $|f^{(j)}(t)|\le L_p^j$ for $1\le j\le p$ and $t\ge\tau/2$, uniformly in $b$ and $\xi$.
With $\delta=\pi/8$ and $M_A=e^{A/2}/(1-e^{-A})$, the Euler inversion error satisfies
\begin{equation}\label{eq:error-euler}
  |E_{n,m}f-f(\tau)|\le\frac{1}{e^A-1}
  +\frac{2M_A}{(p-1)n^{p-1}}\left(\frac{p}{\delta}+\frac{A}{2\pi}+\frac{\tau L_p}{\pi}\right)^p
  +\frac{M_A\cos^m(\delta/2)}{\sin(\delta/2)}.
\end{equation}
The first term comes from periodizing $f$ in time.
The other two bound the error of the binomially averaged Fourier partial sums near and away from the inversion point, respectively.

\noindent\textit{Euler inversion.}
For $-\pi<\theta<\pi$, define
\begin{align*}
  G(\theta)&=e^{-A\theta/(2\pi)}
  \sum_{j\ge0}e^{-jA} f((2j+1)\tau+\tau\theta/\pi),
\end{align*}
and extend it periodically.
In the $j$th summand, the substitution $t=(2j+1)\tau+\tau\theta/\pi$ takes $\theta\in(-\pi,\pi)$ to $t\in(2j\tau,2(j+1)\tau)$.
These intervals cover $(0,\infty)$ up to their endpoints, so the Fourier coefficients are
\begin{align*}
  \frac{1}{2\pi}\int_{-\pi}^{\pi} G(\theta)e^{-i\ell\theta}\,d\theta
  &=\frac{(-1)^\ell e^{A/2}}{2\tau}\mathcal U_a(\Lambda_\ell,\xi;b,R_0).
\end{align*}
Thus $E_{n,m}f$ is the binomial average of the Fourier partial sums of $G$ of orders $n$ through $n+m$, evaluated at $\theta=0$.
Periodization introduces the error $G(0)-f(\tau)=\sum_{j\ge1}e^{-jA}f((2j+1)\tau)$.
Since $|f|\le1$, its modulus is at most $1/(e^A-1)$, as in the time discretization bound of \citet[eq.~(17)]{cai2017}.
This term attains the bound under the reflecting boundary condition when $b=0$ and $\xi=0$, since then $f(t)=1$ for $t>0$.

To use the time derivative bounds near $\theta=0$, let $\psi$ be the convolution of the indicator of $[-2\delta,2\delta]$ with $p$ uniform densities on $[-\delta/p,\delta/p]$.
Then $\psi=1$ on $[-\delta,\delta]$, $\psi=0$ outside $[-3\delta,3\delta]$, and its weak derivatives satisfy $\|\psi^{(j)}\|_\infty\le(p/\delta)^j$ for $j\le p$.
On its support, the smallest time argument in $G$ is at least $\tau(1-3\delta/\pi)=5\tau/8$.
Leibniz's rule gives $\|(\psi G)^{(p)}\|_\infty\le M_A(p/\delta+A/(2\pi)+\tau L_p/\pi)^p$.
Integrating by parts $p$ times bounds each nonzero Fourier coefficient of $\psi G$ by $\|(\psi G)^{(p)}\|_\infty/|\ell|^p$.
Every partial sum in the average retains the frequencies $|\ell|\le n$, so summing both tails using $\sum_{\ell>n}\ell^{-p}\le n^{1-p}/(p-1)$ gives the second term of~\eqref{eq:error-euler}.

The remaining function $(1-\psi)G$ vanishes on $[-\delta,\delta]$ and has modulus at most $M_A$.
The binomial average of the Dirichlet kernels is
\begin{align*}
  \sum_{k=0}^m \frac{\binom{m}{k}}{2^m}
  \frac{\sin((n+k+1/2)\theta)}{\sin(\theta/2)}
  &=\frac{\sin((n+(m+1)/2)\theta)}{\sin(\theta/2)}\cos^m(\theta/2).
\end{align*}
For $\delta\le|\theta|\le\pi$, its modulus is at most $\cos^m(\delta/2)/\sin(\delta/2)$, which gives the third term of~\eqref{eq:error-euler}.
With $A=2\log n$, $m=n$, and $p=5$, the three bounds are $1/(n^2-1)$, $O(n^{-3}(1+\log n)^5)$, and $O(n\cos^n(\pi/16))$, respectively.
Their sum is $O(n^{-2})$ uniformly in $b$ and $\xi$ as $n\to\infty$.

\noindent\textit{A uniform bound on the time derivatives.}
Let $u(t,r,x)$ be the expectation of $e^{i\xi V_t}\mathbf1_{\{R_t>b\}}$ under $\mathbb Q^a$ when $(R,V)$ starts at $(r,x)$, so $f(t)=u(t,R_0,0)$.
Keeping both starting coordinates puts $b$ and $\xi$ only in the payoff, whose modulus is bounded by one.
As shown in \ref{app:backward-fourier}, the backward equation for $u$ has diffusion matrix $\mathsf A=\bigl(\begin{smallmatrix}D(r)&\rho-r\\\rho-r&1\end{smallmatrix}\bigr)$ and drift $\mathsf b=((1-a)(r-\rho)-k/r,a-1/2)$, where $k=\beta/[2(1-\beta)]$.
On an interior strip about $R_0>0$, the coefficients are smooth and the diffusion matrix is uniformly positive definite, so interior parabolic regularity gives smoothness of $u$ at positive times under either boundary condition \citep[Chapter~III]{taylor1981}.
We give the constants explicitly to obtain a computable $L_p$ in~\eqref{eq:error-euler}.

Take $c^2=1-\rho^2$, $s_0=\min\{1,R_0/2,\sqrt{\tau}/2\}$, $r_-=R_0-s_0$, $M_r=|R_0-\rho|+s_0$, and $\overline D=M_r^2+c^2$.
On $|r-R_0|\le s_0$, define
\begin{equation*}
  \begin{aligned}
    \lambda&=c^2/(1+\overline D),&
    A_0&=(\overline D^2+2M_r^2+1)^{1/2},\\
    A_1&=(4M_r^2+2)^{1/2},& A_2&=2,\\
    b_0&=\big[(|1-a|M_r+k/r_-)^2+(a-1/2)^2\big]^{1/2},&
    b_1&=|1-a|+k/r_-^2,\qquad b_2=2k/r_-^3 .
  \end{aligned}
\end{equation*}
The determinant $c^2$ and the trace bound $1+\overline D$ give the lower bound $\lambda$ for the smallest eigenvalue of $\mathsf A$.
The quantities $A_j$ and $b_j$ bound the Euclidean norms over all entries of the spatial derivatives of order $j$ of $\mathsf A$ and $\mathsf b$, respectively.
On a backward cylinder of radius $h\le1$ contained in this strip, rescaling space by $h$ and time by $h^2$ gives coefficients $\mathsf A(x_*+hx)$ and $h\mathsf b(x_*+hx)$, with the first coordinate understood in their arguments.
Their derivatives of order $j$ acquire factors $h^j$ and $h^{j+1}$, respectively, so the same coefficient bounds and ellipticity constant apply on the unit cylinder.
We first bound one time derivative at the center of this cylinder by $S h^{-2}\sup |u|$ in the original coordinates.
For this estimate take
\begin{align*}
  C_\phi &=1+(8+4\sqrt2)A_0/2+4b_0,\\
  D_1&= A_1^2/(2\lambda)+2b_1+C_\phi+64A_0^2/\lambda,\\
  D_2&=2A_1^2/\lambda+A_2+4b_1+b_2+256A_0^2/\lambda+2C_\phi,\\
  z_1&=\lambda/[2(1+D_1)],\qquad
  z_2=\min\{\lambda/[2(1+b_2)],z_1\lambda/[4(1+D_2)]\},\\
  S&=A_0/(2\sqrt{z_2})+b_0/\sqrt{z_1},\qquad
  L_p=4S p^2/s_0^2 .
\end{align*}
To prove the one-derivative estimate, let $\mathcal P$ denote $\partial_t-\frac12\mathsf A:D^2-\mathsf b\cdot D$ after rescaling and put $\phi=(1+t)(1-|x|^2)^2$ on $[-1,0]\times\{|x|\le1\}$.
Write $Y_j=|D^j u|^2$, summing over all ordered spatial derivatives and over the real and imaginary parts.
The product rule gives $\mathcal P Y_0\le-\lambda Y_1$.
Differentiating the equation once and twice gives respectively
\begin{align*}
  \mathcal P Y_1&\le-\lambda Y_2/2+(A_1^2/(2\lambda)+2b_1)Y_1,\\
  \mathcal P Y_2&\le-\lambda Y_3/2+(2A_1^2/\lambda+A_2+4b_1+b_2)Y_2+b_2Y_1 .
\end{align*}
For example, the terms containing $D\mathsf A$ in the second inequality are at most $2A_1\sqrt{Y_2Y_3}$.
Use $|D\phi|\le4\sqrt{\phi}$, $\mathcal P\phi\le C_\phi$, and $|D Y_j|\le2\sqrt{Y_jY_{j+1}}$ in these inequalities.
They give $\mathcal P(\phi Y_1)\le D_1Y_1-\lambda\phi Y_2/4$ and $\mathcal P(\phi^2Y_2)\le b_2Y_1+D_2\phi Y_2$.
The choices of $z_1$ and $z_2$ give $z_1D_1+z_2b_2\le\lambda$ and $z_2D_2\le z_1\lambda/4$, hence $\mathcal P(Y_0+z_1\phi Y_1+z_2\phi^2Y_2)\le0$.
Since $\phi$ vanishes on the parabolic boundary and $\phi(0,0)=1$, the maximum principle bounds $z_1Y_1+z_2Y_2$ at the final center by $\sup |u|^2$.
The PDE there gives $|\partial_t u|\le S\sup |u|$ on the rescaled cylinder, hence $|\partial_t u|\le S h^{-2}\sup |u|$ in the original coordinates.

For $t\ge\tau/2$, nest cylinders ending at $(t,R_0,0)$ with radii from $s_0/2$ to $s_0$ in increments $h=s_0/(2p)$.
Each cylinder lies in $r\ge R_0/2$ and at times at least $\tau/4$, and a backward cylinder of radius $h$ about any point of a smaller cylinder lies in the next larger one.
Since the coefficients are independent of time, each time derivative solves the same PDE.
Starting from $|u|\le1$ on the largest cylinder and applying the estimate successively on smaller cylinders gives $|f^{(j)}(t)|\le(Sh^{-2})^j=L_p^j$ for $1\le j\le p$.

\subsubsection{Error in the evaluation of \texorpdfstring{$\mathcal U_a$}{U\textunderscore a}}\label{app:error-nodes}

Fix $A>0$ and integers $n,m\ge1$ in~\eqref{eq:euler-chi}.
The grid $\mathcal G$ has $N_1$ Fourier frequencies and $N_2=2(n+m)+1$ Laplace nodes.
We first bound the error from retaining $d$ terms in each ODE series, in exact arithmetic, and then propagate this error through the two inversions.

\noindent\textit{One denominator for all thresholds.}
Fix one pair $(\Lambda,\xi)\in\mathcal G$.
Although $W(b)\ne0$ for every $b>0$, its magnitude can tend to zero at an endpoint.
We use Abel's identity to express $W(b)$ in terms of $W(R_0)$, so the denominator that we approximate is the same for all $b$.
Write $z=a+i\xi$, $\gamma=\beta/(1-\beta)$, and $D(x)=1-2\rho x+x^2$.
Abel's identity for the homogeneous ODE gives $W(x)=JG(x)$, where
\begin{align*}
  G(x)&=x^\gamma D(x)^{\,z-1-\gamma/2}
  \exp\!\left(\gamma\rho\int_0^x\frac{dt}{D(t)}\right),
  \qquad J=W(R_0)/G(R_0)\ne0 .
\end{align*}
Here the powers of $D(x)>0$ use its real logarithm, and $G'/G=[2(z-1)(x-\rho)+\gamma/x]/D(x)=W'/W$.
With $c=\sqrt{1-\rho^2}$, the integral equals $[\arctan((x-\rho)/c)+\arctan(\rho/c)]/c$.
For $b>0$, the two branches of~\eqref{eq:tail-matched} at $r=R_0$ can now be written as
\begin{align*}
  \mathcal U_a(\Lambda,\xi;b,R_0)
  &=\frac{\mathbf1_{\{b<R_0\}}+N(b)/J}{\Lambda-\delta_a(\xi)},\\
  \intertext{where}
  N(b)&=
  \begin{cases}
    u_\infty(R_0)\,u_0'(b)/G(b),&0<b<R_0,\\
    u_0(R_0)\,u_\infty'(b)/G(b),&b\ge R_0 .
  \end{cases}
\end{align*}

\noindent\textit{Evaluation near zero and infinity.}
Take $l=\min\{1/8,R_0/2\}$ and $R=\max\{8,2R_0\}$.
Write $F(x)=\sum_{j\ge0}A_jx^j$ and $S(t)=\sum_{j\ge0}C_jt^j$ for the series in~\eqref{eq:endpoint-series}.
For $0<b\le l$, put $G_0(b)=G(b)/b^\gamma$ and evaluate the left derivative factor as
\begin{align*}
  \frac{u_0'(b)}{G(b)}
  &=\begin{cases}
    \displaystyle\frac{\theta F(b)+bF'(b)}{G_0(b)},
    &\text{under the absorbing boundary condition},\\[6pt]
    \displaystyle\frac{b^{1-\gamma}}{G_0(b)}\,\frac{F'(b)}{b},
    &\text{under the reflecting boundary condition}.
  \end{cases}
\end{align*}
In the first case $\theta=1+\gamma$.
In the second case $A_1=0$, so $F'(b)/b=\sum_{j\ge2}jA_j b^{j-2}$, and $\gamma<1$.
These formulas give the limits $\theta$ and zero, respectively, at $b=0$.
Thus at $b=0$ we use $N(0)=\theta u_\infty(R_0)$ under the absorbing boundary condition and $N(0)=0$ under the reflecting boundary condition.
This gives~\eqref{eq:tail-at-zero} with the same denominator $J$, since $G(b)/b^\gamma\to1$ and the limit in \ref{app:ode-matching} gives $u_\infty(0)=-J/\theta$ under the absorbing boundary condition.
For $b\ge R$, put $t=1/b$ and $G_\infty(t)=G(b)/b^{2z-2}$.
Since $m_-+m_+=2z-1$, evaluate the other factor as
\begin{align*}
  \frac{u_\infty'(b)}{G(b)}
  &=\frac{b^{-m_+}}{G_\infty(t)}\,[m_-S(t)-tS'(t)] .
\end{align*}
Here $|b^{-m_+}|\le1$ because $\operatorname{Re}m_+>0$.
To bound $1/G_0$ and $1/G_\infty$ in modulus on these intervals, use $D(b)/b^2=D(1/b)$, the extrema of $D$ on $[0,1/8]$, and $0\le\int_0^b dt/D(t)\le\pi/\sqrt{1-\rho^2}$.

In these formulas retain terms $j=0,\ldots,d-1$ before differentiating the series.
By~\eqref{eq:endpoint-majorant} at $q=1/2$, $|A_j|\le M_0(1/2)2^j$ and $|C_j|\le M_\infty(1/2)2^j$.
On these intervals the series arguments $b$ and $1/b$, respectively, are at most $1/8$.
The discarded terms are therefore bounded by geometric sums with ratio $1/4$, with an additional factor $j$ for a differentiated term.
In particular, the error in $F'(b)/b$ is at most $64M_0(1/2)\sum_{j\ge d}j4^{-j}\le128M_0(1/2)2^{-d}$ for $d\ge2$.
The same sums bound the errors in the other endpoint factors by computable multiples of $2^{-d}$.
Evaluating the series and their derivatives at $l$ and $R$ also gives bounds for the starting vectors $(u,u')$ and their errors.

\noindent\textit{Continuation and division.}
On $[l,R]$ use a finite partition containing $R_0$.
For example, take each interval of length at most $h/2$, where $h=\min\{l,\sqrt{1-\rho^2}\}/2$.
From either end $y$ of an interval use the first $d$ Taylor terms of the transfer matrix for $(u,u')$ starting from the identity, including for a partial step to $b$.
On the disk $|x-y|\le h$ its norm is at most $T_y=\exp(hK_y)$, where $K_y$ is the coefficient bound in \ref{app:endpoint-truncation} at center $y$ and radius $h$.
Cauchy's estimate bounds the tail on the entire step by $2T_y2^{-d}$.
These estimates apply also when continuing from the right.

For each exact factor $X$ and its approximation $X_d$, keep bounds $S_X$ and $E_X$ satisfying $\|X\|\le S_X$ and $\|X-X_d\|\le E_X2^{-d}$, using the induced infinity norm for matrices.
Use $(T_y,2T_y)$ for each transfer, the endpoint bounds above for its starting vector, and zero error for exact elementary factors.
For a sum add the bounds, and for a product use
\begin{align*}
  S_{XY}&=S_XS_Y,\qquad
  E_{XY}=S_XE_Y+S_YE_X+E_XE_Y.
\end{align*}
These rules follow by expanding $X_dY_d-XY$.
On $[l,R]$ the explicit formula for $G$ bounds $1/|G|$ using positive lower and finite upper bounds for $b$ and $D(b)$.
Taking maxima over the finite partition and the two endpoint intervals yields $S_N,E_N$ valid for every $b\ge0$, and evaluating $W(R_0)/G(R_0)$ by the same rules gives $E_J$.
At this node, increase the number $s\ge2$ of retained terms until $w=|J_s|-E_J2^{-s}>0$.
The error bound for $J_s$ gives $|J|-2E_J2^{-s}\le w\le|J|$, so the calculation terminates since $J\ne0$.
Make this calculation once per node and choose the smallest integer $d_{\mathcal G}\ge2$ such that $E_J2^{-d_{\mathcal G}}\le w/2$ at every node.
Then $|J_d|\ge w/2$ for $d\ge d_{\mathcal G}$, and the quotient identity gives, uniformly in $b$,
\begin{align*}
  &\left|\frac{N_d(b)}{J_d}-\frac{N(b)}{J}\right|
  \le 2\left(\frac{E_N}{w}+\frac{S_NE_J}{w^2}\right)2^{-d}.
\end{align*}
Restoring the factor $1/(\Lambda-\delta_a(\xi))$ and taking the maximum over the finite grid gives the computable constant
\begin{align*}
  C_{\mathcal G}&=\max\!\left\{1,\;
  \max_{(\Lambda,\xi)\in\mathcal G}\frac{2}{|\Lambda-\delta_a(\xi)|}
  \left(\frac{E_N}{w}+\frac{S_NE_J}{w^2}\right)\right\}.
\end{align*}
For $d\ge d_{\mathcal G}$, this bounds the absolute error in $\mathcal U_a$ by $C_{\mathcal G}2^{-d}$ at every grid point and for every $b\ge0$.

\noindent\textit{Propagation through the inversions.}
Fix an integer $p\ge2$, let $\delta=\pi/8$, and take $L_p$ from \ref{app:error-euler}.
For $\pi>\bar{M}\Delta_\xi$, $K\ge H$, and $d\ge d_{\mathcal G}$, the full bound is
\begin{equation}\label{eq:general-cdf-error}
  \begin{split}
    &\sup_{v\in\mathcal V}\sup_{b\ge0}|\widehat H_v(b)-H_v(b)|\\
    &\quad\le \underbrace{\frac{2}{\exp\!\left\{2\pi(\pi-\bar{M}\Delta_\xi)/(\tau\Delta_\xi^2)\right\}-1}}_{\text{Fourier spacing}}
    +\underbrace{\frac{3\Delta_\xi}{\pi g_*}
    \left(\frac12+\frac{1}{e^{\kappa\Delta_\xi}-1}\right)e^{-\kappa K}}_{\text{Fourier cutoff}}\\[3pt]
    &\qquad+ \underbrace{\frac{K}{\pi g_*(e^A-1)}}_{\text{time periodization}}
    +\underbrace{\frac{2K e^{A/2}}{\pi g_*(1-e^{-A})(p-1)n^{p-1}}
    \left(\frac{p}{\delta}+\frac{A}{2\pi}+\frac{\tau L_p}{\pi}\right)^p}_{\text{Euler partial sums}}
    +\underbrace{\frac{K e^{A/2}\cos^m(\delta/2)}
    {\pi g_*(1-e^{-A})\sin(\delta/2)}}_{\text{Euler averaging}}\\[3pt]
    &\qquad+ \underbrace{\frac{K e^{A/2}(2n+m+1)}{2\tau\pi g_*}\,C_{\mathcal G}2^{-d}}_{\text{ODE series truncation}} .
  \end{split}
\end{equation}
For any Fourier grid, the bounds in~\eqref{eq:error-spacing} and~\eqref{eq:error-cutoff} may replace the first two terms.

The exact Fourier integral, its infinite trapezoidal sum, and its finite trapezoidal sum all use the exact $\chi_a$.
After division by $g_{a,\tau}(v)$, the differences between these successive evaluations are bounded by~\eqref{eq:error-spacing} and~\eqref{eq:error-cutoff}, respectively.
For $P>2\bar{M}$, the $\ell$th term in~\eqref{eq:error-spacing} is at most $2\exp[-\ell(P^2-2P\bar{M})/(2\tau)]$, by $\cosh x\le e^{|x|}$ and $\ell^2\ge\ell$.
For $K\ge H$, $u(x)\le3e^{-\kappa x}$ at all the omitted frequencies, including the omitted half weight at $K$.
Summing the two geometric series gives the first two terms in~\eqref{eq:general-cdf-error}.
Replacing each exact $\chi_a$ in the finite sum by its Euler approximation with exact transform inputs introduces the error bounded at each frequency by~\eqref{eq:error-euler}.

Let $\eta$ bound the absolute error in each transform input to~\eqref{eq:euler-chi}.
Replacing the exact transform values by $\widehat{\mathcal U}_a$ changes a partial sum of order $n+k$ by at most $(2n+2k+1)\eta$ before multiplication by $e^{A/2}/(2\tau)$.
Averaging over $k$ gives
\begin{align*}
  \frac{e^{A/2}}{2\tau}\sum_{k=0}^m 2^{-m}\binom{m}{k}(2n+2k+1)\eta
  &=\frac{e^{A/2}(2n+m+1)}{2\tau}\,\eta .
\end{align*}
Adding~\eqref{eq:error-euler} bounds the error at each frequency $\xi_j$.
Since $|e^{-i\xi_jv}|=1$, taking the real part in~\eqref{eq:numerical-conditional-cdf} cannot increase this bound.
The trapezoidal weights are nonnegative, and their sum multiplied by the spacing is $\Delta_\xi(1/2+N_1-2+1/2)=K$.
Dividing by $\pi g_{a,\tau}(v)$ therefore multiplies the frequency error by at most $K/(\pi g_*)$ after summation.
Thus the total contribution of the transform inputs to the CDF error is at most $K e^{A/2}(2n+m+1)\eta/(2\tau\pi g_*)$.
Taking $\eta=C_{\mathcal G}2^{-d}$ gives the last term of~\eqref{eq:general-cdf-error}.

\noindent\textit{The simplified bound and a joint choice of parameters.}
If $\bar{M}\Delta_\xi\le\pi/2$, the exponent in the denominator of the spacing term in~\eqref{eq:general-cdf-error} is at least $\pi^2/(\tau\Delta_\xi^2)$.
For $\Delta_\xi\le1$ this bounds the spacing term by $2e^{-\pi^2/(\tau\Delta_\xi^2)}/(1-e^{-\pi^2/\tau})$, and $\Delta_\xi/(e^{\kappa\Delta_\xi}-1)\le1/\kappa$ bounds the prefactor in the cutoff term.
Take $m=n\ge2$, $A=2\log n$, and $p=5$ in~\eqref{eq:general-cdf-error}.
With $\delta=\pi/8$, let $\lambda_\delta=-\log\cos(\delta/2)>0$ and use the value of $L_5$ in \ref{app:error-euler}.
One choice of $C$ in~\eqref{eq:uniform-cdf-error} is
\begin{equation}\label{eq:explicit-cdf-constant}
  \begin{split}
    C=\max\biggl\{& \frac{2}{1-e^{-\pi^2/\tau}},\
    \frac{3}{\pi g_*}\left(\frac12+\frac1\kappa\right),\
    \frac{7}{4\tau\pi g_*},\\
    &\frac{1}{3\pi g_*}\left[
    4+\left(\frac5\delta+\frac{\tau L_5+\log 2}{\pi}\right)^5
    +\frac{4}{\sin(\delta/2)}\left(\frac{3}{e\lambda_\delta}\right)^3\right]\biggr\}.
  \end{split}
\end{equation}
The first two entries follow from the spacing and cutoff estimates above.
The third follows from $n(3n+1)/(2n^2)\le7/4$ in the ODE term.
For the last entry, divide the three Laplace inversion terms by $K/n^2$ and use $(1-n^{-2})^{-1}\le4/3$.
In the partial-sum term, $x^{-1}(5/\delta+(\tau L_5+\log x)/\pi)^5$ is decreasing for $x\ge2$, since $5/\delta>5/\pi$.
In the averaging term, $n^3 e^{-\lambda_\delta n}\le(3/(e\lambda_\delta))^3$.

For example, take $n=t$, $\Delta_\xi=1/t$, and $N_1=t^2+1$ for an integer $t\ge2$, so $K=t$.
The Fourier grid then satisfies the stated conditions for all sufficiently large $t$, and the factor multiplying the transform error is $O(t^3)$.
On each grid choose $d\ge\max\{d_{\mathcal G},\lceil\log_2(C_{\mathcal G} t^4)\rceil\}$, so the series error at each node is at most $t^{-4}$.
The right-hand side of~\eqref{eq:uniform-cdf-error} is then $O(t^{-1})$ in the grid parameter $t$, with the number of retained terms determined separately for each grid by $C_{\mathcal G}$ and $d_{\mathcal G}$.

Given a spacing $\Delta_\xi>0$ and a target cutoff $K_{\min}>0$, take $N_1=1+\lceil K_{\min}/\Delta_\xi\rceil$ and use the resulting $K=(N_1-1)\Delta_\xi$ in~\eqref{eq:general-cdf-error}.
For any choice of $A,n,m$, the ODE truncation contribution in~\eqref{eq:general-cdf-error} is at most $\varepsilon_{\rm ODE}>0$ if we retain
\begin{align*}
  d &\ge \max\!\left\{d_{\mathcal G},
  \left\lceil\log_2\!\left(
  \frac{K e^{A/2}(2n+m+1) C_{\mathcal G}}
  {2\tau\pi g_*\,\varepsilon_{\rm ODE}}\right)\right\rceil\right\}
\end{align*}
terms in each series.
For another ODE solver, a uniform bound $\eta$ on its absolute error at each transform node gives a CDF error contribution of at most $K e^{A/2}(2n+m+1)\eta/(2\tau\pi g_*)$ over the thresholds for which the bound holds.

\noindent\textit{Other ODE solvers.}
An alternative way to obtain a node error bound, also at $b=0$, is to bound the residual in~\eqref{eq:tail-ode}.
At a fixed node let $\mathcal L_{a,\xi}$ denote the spatial operator on the right of~\eqref{eq:chi-pde}, including its term of order zero.
Let $w$ be a bounded approximation that is continuously differentiable on $(0,\infty)$ and piecewise twice continuously differentiable with bounded one-sided second derivatives near each of finitely many positive joins.
Under the absorbing boundary condition assume continuity at zero, and under the reflecting boundary condition assume $w$ is analytic at zero with $w'(0)=0$.
If $E$ bounds $|(\Lambda-\mathcal L_{a,\xi})w(r)-\mathbf1_{\{r>b\}}|$ over all $r>0$ away from the joins, then
\begin{align*}
  |w(R_0)-\mathcal U_a(\Lambda,\xi;b,R_0)|
  &\le \frac{E}{\operatorname{Re}\Lambda}
  +\begin{cases}
    |w(0)|,&\text{under the absorbing boundary condition},\\
    0,&\text{under the reflecting boundary condition}.
  \end{cases}
\end{align*}
Indeed, apply the stopped product formula from \ref{app:ode-matching} to $e^{-\Lambda t+i\xi V_t}w(R_t)$.
Continuity of $w'$ removes the local time terms at the joins, and the discounted integral of the residual is bounded by $E/\operatorname{Re}\Lambda$.
Stopping at zero under the absorbing boundary condition adds at most $|w(0)|$.
Under the reflecting boundary condition the argument with $R^2$ in \ref{app:ode-matching} gives no boundary term.
The terminal contribution at time $t$ has modulus at most $e^{-t\operatorname{Re}\Lambda}\|w\|_\infty$ and tends to zero.
If $\widehat{\mathcal U}_a$ differs from $w(R_0)$, add their absolute difference to this bound.

\subsection{Proof of Corollary~\ref*{cor:conditional-quantile-error}}\label{app:conditional-quantile-error}

Fix $v$ and write $p=H_v(0)$ and $\widehat p=\widehat H_v(0)$.
Under the absorbing boundary condition, clipping to $[0,1]$ preserves the error bound $|\widehat p-p|\le\varepsilon$ because $p\in[0,1]$.
The two tests use the same $U$ and disagree exactly when $\min(p,\widehat p)<U\le\max(p,\widehat p)$.
Given $V_\tau=v$, both thresholds are fixed and $U$ is uniform on $(0,1)$, so the probability of disagreement is the length $|\widehat p-p|$ of this interval.
Under the reflecting boundary condition, $p=\widehat p=0$.

Suppose $\varepsilon<U<1-\varepsilon$.
We show that both branches of the procedure satisfy
\begin{align*}
  H_v^{-1}(U-\varepsilon)&\le B,\qquad L\le H_v^{-1}(U+\varepsilon).
\end{align*}
If $U\le\widehat p$, then $L=B=0$ and $U-\varepsilon\le p$, so the lower quantile is zero.
If $U>\widehat p$, the endpoint comparisons in Corollary~\ref{cor:conditional-quantile-error} hold for $L=0$ and all sufficiently large $B$, since $H_v(B)\to1$ and $U+\varepsilon<1$.
For any interval satisfying those comparisons, the CDF error bound gives $H_v(B)\ge U-\varepsilon$ and $H_v(L)<U+\varepsilon$.
The two quantile inequalities now follow from~\eqref{eq:ratio-quantile} and the right continuity of $H_v$.

Thus $[L,B]$ intersects $[H_v^{-1}(U-\varepsilon),H_v^{-1}(U+\varepsilon)]$.
Every $\widehat R_\tau\in[L,B]$ is within $\Delta$ of a point in this intersection, and the midpoint is within $\Delta/2$ of that point.
This proves~\eqref{eq:conditional-quantile-error} and its midpoint bound using only the comparisons at zero and the two endpoints.

Finally, the nondecreasing function $H_v^{-1}$ has at most countably many discontinuities in $(0,1)$.
Since $U$ is uniform on $(0,1)$, it is a continuity point with conditional probability one.
Along any sequence using the same $U$ for which $\varepsilon$ and $\Delta$ tend to zero almost surely, $U-\varepsilon$ and $U+\varepsilon$ eventually lie in $(0,1)$ and both quantiles in~\eqref{eq:conditional-quantile-error} converge to $H_v^{-1}(U)$ almost surely.
The estimate $\widehat R_\tau$ therefore converges to $H_v^{-1}(U)$ almost surely under the conditional law.

\end{document}